\documentclass[aps,prb,reprint,superscriptaddress,longbibliography,floatfix]{revtex4-2}
\usepackage{amsmath,amssymb,bm}
\usepackage{graphicx}
\usepackage[hidelinks]{hyperref}
\newcommand{\KW}{\operatorname{KW}}
\newcommand{\D}{\mathsf D}
\newcommand{\trans}{T}

\begin{document}
\title{Deforming exact Kramers--Wannier duality in finite-range spin chains}
\author{Rintaro Masaoka}
\author{Weiguang Cao}
\affiliation{Department of Physics, The Hong Kong University of Science and Technology, Clear Water Bay, Kowloon, Hong Kong}
\date{\today}
\begin{abstract}
We deform the lattice Kramers--Wannier duality so that it can spread local operators over arbitrarily long distances while still relating finite-range spin Hamiltonians.
Our construction replaces the ordinary Majorana shift by an exponentially localized linear transformation.
For each deformation, we classify and construct all pairs of finite-range Hamiltonians exchanged by the duality in translation- and spin-flip-invariant spin-$1/2$ chains.
When the two Hamiltonians coincide, the deformed duality becomes an exact lattice symmetry.
We find that the momentum dependence of the duality determines whether the Hamiltonians are restricted to free Majoranas or can accommodate interactions of arbitrarily high order.
As applications, we uncover hidden lattice dualities along two Ising critical branches of the transverse-field Ising chain with a cluster interaction.
We also deform the spin chains of Rahmani \emph{et al.}\ and O'Brien and Fendley, realizing a common exact duality symmetry even at unequal transverse-field and Ising couplings.
\end{abstract}
\maketitle

\section{Introduction}

Kramers--Wannier (KW) duality~\cite{kramerswannier1941} in the critical
Ising model is a paradigmatic example of a non-invertible
symmetry~\cite{seibergseifnashrishao}.
For a quantum spin chain, the critical theory describes the
low-energy, long-distance limit. In some chains, KW duality
is also an exact symmetry of the lattice Hamiltonian.
The duality operator then commutes with the Hamiltonian on the
full Hilbert space. The symmetry can constrain the behavior of
neighboring spins and can persist even when interactions open a gap.

Consider the transition from a ferromagnet to a paramagnet in the
transverse-field Ising chain. The Ising coupling favors alignment
of neighboring spins, while the transverse field flips individual
spins. KW duality exchanges these two couplings
and takes the ordered phase into the disordered
phase~\cite{fradkinsusskind1978}. In terms of
Pauli operators, the duality sends the transverse field $X_j$ to the
Ising bond $Z_{j-1}Z_j$ and the bond $Z_jZ_{j+1}$ to $X_j$.
At equal positive couplings the Hamiltonian is invariant, so the
duality is exact on the lattice~\cite{seibergseifnashrishao,aasen2016,seibergshao}.

One consequence is an identity for spin correlations. Multiplying
the $r$ consecutive bonds from site $j$ to site $j+r$ gives
$Z_jZ_{j+r}$, since each interior spin occurs twice. KW duality
sends each bond $Z_\ell Z_{\ell+1}$ to $X_\ell$. In the self-dual
ground state we therefore have~\cite{seibergseifnashrishao}
\begin{equation}
 \langle Z_jZ_{j+r}\rangle
 =\left\langle\prod_{\ell=j}^{j+r-1}X_\ell\right\rangle .
\end{equation}
The string on the right flips all spins in an interval, creating
a domain wall at each end in an ordered background. Its expectation
value is the disorder correlation function. In the critical theory,
KW duality exchanges the order and disorder fields, so their
two-point functions decay with the same power of
distance~\cite{kadanoffceva1971,frohlich2004,frohlich2007}.
The lattice symmetry equates the two correlations even one lattice
spacing apart.

The same field--bond exchange can remain a symmetry when interactions
open a gap. In the O'Brien--Fendley model, the self-dual chain passes
through a tricritical point from an Ising critical phase into a gapped
phase~\cite{obrienfendley}. Duality now relates distinct
ground states of the same Hamiltonian. Two ordered ground states
related by spin flip coexist
with a disordered ground state~\cite{seibergseifnashrishao,obrienfendley}.

Conversely, the ordinary field--bond exchange can fail even at
an Ising transition. The transverse-field Ising chain with a
cluster interaction~\cite{kopp2005} has two critical branches
described by the same bulk Ising conformal field theory~\cite{verresen,yuli2024}.
The cluster term is the product of two consecutive bonds and a
transverse field. Under ordinary KW duality it transforms as
\begin{equation}
 \begin{aligned}
 Z_jX_{j+1}Z_{j+2}&=(Z_jZ_{j+1})(Z_{j+1}Z_{j+2})X_{j+1}\\
 &\longmapsto X_jX_{j+1}Z_jZ_{j+1}=-Y_jY_{j+1}.
 \end{aligned}
\end{equation}
The Hamiltonian contains no such $YY$ interaction.

Can a different KW transformation relate Hamiltonians on
opposite sides of an Ising transition in this chain?
If so, does it become an exact symmetry at the transition?

If duality exchanges two Hamiltonians, it leaves their sum
invariant. For ordinary KW duality we can start
with a finite-range Hamiltonian built from products of fields and
bonds, summed over translations. The dual Hamiltonian also has
finite range because each product maps to another finite product.
Applying the exchange twice translates each product by one site
and hence returns the original Hamiltonian.

The challenge in changing the duality is to keep both Hamiltonians
finite range. A construction based on integrability gives a
deformed KW duality that takes the transverse-field Ising chain
to another nearest-neighbor chain~\cite{zhu}.
Seifnashri and Shao also constructed a deformation of the
sequential circuit for KW duality that gives an exact symmetry
of the transverse-field Ising chain away from criticality~\cite{seifnashrishao2026}.
In general, however,
even a single field can transform into a sum of operators of
arbitrarily long range. For the dual Hamiltonian to have finite
range, all contributions beyond some distance must cancel exactly
in the full sum, even if their coefficients \mbox{decay exponentially}.

For a given KW transformation, which finite-range spin Hamiltonians
have finite-range duals? When is a Hamiltonian equal to its dual?

We classify and construct all finite-range dual pairs for a
family of deformations of KW duality.
We take both Hamiltonians to be invariant under lattice translations
and the global spin flip. To deform
the duality, we use the Jordan--Wigner representation, in which
each spin contributes two Majoranas. Ordinary KW duality shifts
the resulting sequence by one Majorana~\cite{seibergshao,jordanwigner1928,pfeuty1970}.
We replace this shift by a linear transformation that can mix
Majoranas over arbitrarily long distances with exponentially
decaying coefficients. We preserve the anticommutation relations
and require that applying the transformation twice translate
the chain by one spin site.

For some dualities, only free Majorana chains can form
finite-range dual pairs. Every finite-range self-dual chain
is then gapless. The remaining dualities also allow
interactions among Majoranas. For each of them we construct
both a gapless chain of free Majoranas and a gapped interacting
chain with the same duality symmetry. The gapped chain has
exactly three ground states on every sufficiently large ring.

A unitary change of basis maps each gapped finite-range
self-dual chain in this class to a finite-range chain with
ordinary KW symmetry. When translation symmetry is unbroken,
the ground-state counting argument of Seiberg, Seifnashri,
and Shao~\cite{seibergseifnashrishao} thus carries over to
the deformed symmetry. The number of asymptotically degenerate
ground states is then a multiple of three.

For the transverse-field Ising chain with a cluster interaction,
we find a family of KW dualities. Each transformation pairs
Hamiltonians along a curve in the phase diagram and becomes
an exact symmetry where the curve crosses an Ising critical
branch. On one branch the duality relates the ferromagnetic
and paramagnetic phases. On the other it relates the
ferromagnetic phase to the symmetry-protected topological
cluster phase. In the Majorana basis, the coefficients of the
KW transformation decay exponentially with distance
until the branches meet at the Lifshitz point~\cite{yuli2024,divakaran2007,niu2012}.
There an exact KW symmetry survives with coefficients that
decay as the inverse distance.

We also deform two interacting chains,
the Majorana chain of Rahmani \emph{et al.}~\cite{rahmani2015,rahmani2015phase}
and the O'Brien--Fendley model~\cite{obrienfendley}.
Both deformations share the same exponentially localized KW
symmetry even when the transverse field and Ising coupling are
unequal. The symmetry can spread a single field term over arbitrarily
long distances, yet both Hamiltonians remain finite-range.

\section{Constructing deformed KW dualities}
\label{sec:setting}

\subsection{Ordinary KW transformation as a Majorana shift}

For an infinite spin-$1/2$ chain with standard Pauli operators
$(X_j,Y_j,Z_j)$ on each site, we consider Hamiltonians
invariant under both one-site translation and the global
$\mathbb Z_2$ spin flip $(X_j,Y_j,Z_j)\mapsto(X_j,-Y_j,-Z_j)$.
We set the lattice spacing to unity.

The local operators
invariant under spin flip are generated by $X_j$ and
$Z_jZ_{j+1}$. Indeed, writing $Y_j=iX_jZ_j$ leaves an even
number of $Z$ operators in each invariant Pauli string.
Each pair $Z_jZ_\ell$ is the product of the bonds between
the two sites.

We assign two Majorana operators $a_j,b_j$ to each spin site~\cite{jordanwigner1928,pfeuty1970} through the Jordan--Wigner transformation,
\begin{equation}
 \begin{aligned}
 a_j&=\Bigl(\prod_{m<j}X_m\Bigr)Z_j,\\
 b_j&=\Bigl(\prod_{m<j}X_m\Bigr)Y_j.
 \end{aligned}
 \label{eq:JW}
\end{equation}
The $\mathbb Z_2$ spin flip acts as fermion parity, changing the sign of every Majorana operator. In an even product of Majoranas, the Jordan--Wigner strings cancel to the left of the leftmost Majorana. The Jordan--Wigner transformation therefore preserves locality on the spin-flip-invariant operator algebra. In particular,
\begin{equation}
 \begin{aligned}
 X_j=ia_jb_j, \quad
 Z_jZ_{j+1}=ib_ja_{j+1}.
 \end{aligned}
 \label{eq:JWidentities}
\end{equation}

The transverse fields and Ising bonds thus correspond
to bilinears on alternating links of the Majorana
chain. The ordinary KW transformation
\begin{equation}
    X_j\longmapsto Z_{j-1}Z_j,\qquad
    Z_jZ_{j+1}\longmapsto X_j
\end{equation}
is implemented by
\begin{equation}
    b_j\longmapsto a_j,\qquad
    a_j\longmapsto b_{j-1}.
\end{equation}

We number the Majoranas consecutively along the chain,
\begin{equation}
\chi_{2j-1}=a_j,\quad
\chi_{2j}=b_j,
\end{equation}
with the standard anticommutation relations $\{\chi_n,\chi_m\}=2\delta_{nm}$.
Denoting the ordinary KW transformation by $\KW_0$, we therefore have
\begin{equation}
 \KW_0(\chi_n)=\chi_{n-1}.
 \label{eq:ordinaryKW}
\end{equation}

This shift preserves the Majorana anticommutation relations. Two successive shifts translate every Majorana by one spin site to the left. These are the two algebraic properties we retain in deforming ordinary KW duality.

\subsection{Deforming the Majorana shift}

We now relax the spatial locality of the ordinary shift. We allow each Majorana to transform into a linear combination of Majoranas on different sites. We require the coefficients to decay exponentially with distance, so that the transformed operator admits an exponentially accurate approximation on a finite interval.

Let $\KW$ denote the deformed transformation of the
Majorana algebra and $\trans$ translation by one spin site
to the right. We apply $\KW$ to products by transforming
each factor. The requirement $\KW^2=\trans^{-1}$
automatically implies translation invariance, since
\begin{equation}
\trans^{-1}\KW=\KW^3=\KW \trans^{-1}.
\end{equation}

The coefficients therefore depend only on the
relative displacement. We write
\begin{equation}
 b_j\overset{\KW}{\longmapsto}\sum_r\bigl(u_r a_{j+r}+v_r b_{j+r}\bigr),
 \label{eq:imageb}
\end{equation}
where $u_r$ and $v_r$ are real by Hermiticity and satisfy
\begin{equation}
    |u_r|+|v_r|\leq C e^{-\mu|r|},
\end{equation}
for some $C,\mu>0$. What restrictions do the
anticommutation relations and $\KW^2=\trans^{-1}$ impose
on $u_r,v_r$? Do they also fix the image of $a_j$?

Since the KW transformation commutes with lattice translations, it acts independently at each momentum. We introduce
\begin{equation}
 a(k)=\sum_j e^{-ikj}a_j,\quad
 b(k)=\sum_j e^{-ikj}b_j,\quad z=e^{ik}.
 \label{eq:fouriercomponents}
\end{equation}
In momentum space the Majorana operators satisfy
\begin{equation}
 \begin{aligned}
 \{a(k),a(k')\}&=\{b(k),b(k')\}=4\pi\delta_{2\pi}(k+k'),\\
 \{a(k),b(k')\}&=0,
 \end{aligned}
 \label{eq:momentumCAR}
\end{equation}
where $\delta_{2\pi}$ is the $2\pi$-periodic Dirac delta
function.

The Fourier transform of $a_{j+r}$ is $z^r a(k)$ and
likewise for $b_{j+r}$.
Fourier transforming the image of $b_j$ in Eq.~\eqref{eq:imageb} gives
$\KW(b(k))=u(z)a(k)+v(z)b(k)$ with
\begin{equation}
 u(z)=\sum_r u_r z^r,\qquad v(z)=\sum_r v_r z^r .
\end{equation}

We parametrize the transformation of the two Majorana
operators at momentum $k$ by
\begin{equation}
 \begin{aligned}
 (a(k),b(k))&\overset{\KW}{\longmapsto}(a(k),b(k))\mathsf K(z)\\
 &=(a(k),b(k))\begin{pmatrix}
 \mathsf K_{aa}(z)&u(z)\\ \mathsf K_{ba}(z)&v(z)
 \end{pmatrix}.
 \end{aligned}
 \label{eq:KWcolumns}
\end{equation}
The second column specifies the transformation of $b(k)$.
Exponential decay of the real-space coefficients makes each entry
of $\mathsf K(z)$ analytic in an annulus containing the unit circle.

To determine the first column, we impose the two
algebraic properties of the ordinary Majorana shift.
Consider first $\{\KW(b(k')),\KW(b(k))\}$.
By the Majorana anticommutation relations in Eq.~\eqref{eq:momentumCAR},
the mixed terms vanish and
the delta function sets $k'=-k$ modulo $2\pi$.
Equating the coefficients of $4\pi\delta_{2\pi}(k+k')$
before and after the transformation gives
\begin{equation}
 \begin{aligned}
  1&=\begin{pmatrix}u(z^{-1})&v(z^{-1})\end{pmatrix}
      \begin{pmatrix}u(z)\\v(z)\end{pmatrix}\\
   &=|u(z)|^2+|v(z)|^2,
 \end{aligned}
 \label{eq:KWnorm}
\end{equation}
where the second equality follows from the reality of
$u_r$ and $v_r$.

Preserving all four anticommutators of $a$ and $b$ gives the
matrix equation whose $bb$ entry is Eq.~\eqref{eq:KWnorm},
\begin{equation}
    \mathsf K(z^{-1})^{\mathsf T}\mathsf K(z)=\mathsf I.
    \label{eq:KWcanonical}
\end{equation}

Translation by one site to the left sends $a(k)$ to
$z^{-1}a(k)$ and $b(k)$ to $z^{-1}b(k)$. We therefore
require
\begin{equation}
    \mathsf K(z)^2=z^{-1}\mathsf I.
    \label{eq:KWsquare}
\end{equation}

Preservation of the anticommutators in Eq.~\eqref{eq:KWcanonical} and the
translation condition in Eq.~\eqref{eq:KWsquare} give two expressions for
the inverse,
\begin{equation}
    \mathsf K(z^{-1})^{\mathsf T}=\mathsf K(z)^{-1}=z\mathsf K(z).
    \label{eq:KW_inverse}
\end{equation}
Equating the second rows of $\mathsf K(z^{-1})^{\mathsf T}$
and $z\mathsf K(z)$ gives
\begin{equation}
    \mathsf K_{ba}(z)=z^{-1}u(z^{-1}),\qquad
    v(z^{-1})=zv(z).
    \label{eq:KW_second_row}
\end{equation}

To determine the remaining entry $\mathsf K_{aa}(z)$, we use
the fact that the upper-right entry of $\mathsf K(z)^2$ must
vanish,
\begin{equation}
    [\mathsf K_{aa}(z)+v(z)]u(z)=0.
    \label{eq:KW_diagonal}
\end{equation}
At $z=-1$, the relation $v(z^{-1})=zv(z)$ gives
$v(-1)=0$. The normalization $|u(-1)|^2+|v(-1)|^2=1$
then gives $|u(-1)|=1$. Thus $u(z)$ is nonzero
on an arc of the unit circle containing $z=-1$.
Dividing the off-diagonal condition in Eq.~\eqref{eq:KW_diagonal} by $u(z)$
on this arc gives
$\mathsf K_{aa}(z)=-v(z)$. By analyticity, this equality
holds throughout the annulus.

The image of $b_j$ therefore uniquely determines the
full transformation matrix,
\begin{equation}
    \mathsf K(z)=
    \begin{pmatrix}
        -v(z) & u(z) \\
        z^{-1}u(z^{-1}) & v(z)
    \end{pmatrix}.
    \label{eq:matrixKW}
\end{equation}
Writing $-v(z)=-z^{-1}v(z^{-1})$, we see that the coefficient
of $z^{-1-r}$ in the first column is $(-v_r,u_r)^{\mathsf T}$.
In real space,
\begin{equation}
 a_j\overset{\KW}{\longmapsto}\sum_r\bigl(u_r b_{j-1-r}-v_r a_{j-1-r}\bigr).
 \label{eq:imagea}
\end{equation}

For $u=1$ and $v=0$ we recover the ordinary KW shift
\begin{equation}
 \mathsf K_0(z)=\begin{pmatrix}0&1\\z^{-1}&0\end{pmatrix}.
 \label{eq:ordinaryKWmatrix}
\end{equation}

The normalization in Eq.~\eqref{eq:KWnorm} and the relation for $v$ in
Eq.~\eqref{eq:KW_second_row} give two necessary conditions on the unit
circle,
\begin{equation}
    |u(z)|^2+|v(z)|^2=1,\qquad
    v(z^{-1})=zv(z).
    \label{eq:KW_conditions}
\end{equation}

Conversely, these two conditions are sufficient.
For the matrix $\mathsf K(z)$ in Eq.~\eqref{eq:matrixKW},
the second condition implies
$\mathsf K(z^{-1})^{\mathsf T}=z\mathsf K(z)$. Direct multiplication
then gives
\begin{equation}
    \begin{aligned}
        z\mathsf K(z)^2
        &= \big[u(z^{-1})u(z)+zv(z)^2\big]\mathsf I \\
        &= \big[u(z^{-1})u(z)+v(z^{-1})v(z)\big]\mathsf I \\
        &= \big[|u(z)|^2+|v(z)|^2\big]\mathsf I \\
        &= \mathsf I,
    \end{aligned}
    \label{eq:KW_sufficiency}
\end{equation}
where we used the reality of the Laurent coefficients
of $u$ and $v$. Hence $\mathsf K(z)^2=z^{-1}\mathsf I$ and
$\mathsf K(z^{-1})^{\mathsf T}\mathsf K(z)=\mathsf I$, as required.

Suppose $u$ and $v$ are analytic in an annulus containing the
unit circle and have real Laurent coefficients. These coefficients
then decay exponentially in both directions, so
the conditions in Eq.~\eqref{eq:KW_conditions} are necessary and sufficient
for the matrix in Eq.~\eqref{eq:matrixKW} to define an exponentially
localized deformed KW duality.

\subsection{The non-invertible KW operator on a spin chain}
\label{sec:periodicKW}

How can we implement the Majorana transformation
$\mathsf K(z)$ on a ring of $L$ spins? To see why the
boundary matters, consider the ordinary KW operator
$\D_0$. It obeys $\D_0 X_j=Z_{j-1}Z_j\D_0$.
The product of the fields is the global spin flip
$\eta=\prod_{j=1}^L X_j$, but every spin appears twice
in the product of the bonds. Thus
\begin{equation}
 \D_0\eta=\left(\prod_{j=1}^L Z_{j-1}Z_j\right)\D_0
 =\D_0,\qquad Z_0=Z_L .
\end{equation}
It follows that $\D_0$ annihilates every state with
$\eta=-1$. We construct the deformed operator $\D$ with
the same projection onto the even sector and the same
fusion rule as $\D_0$~\cite[Sec.~2.4.1 and Appendix~C]{seibergseifnashrishao}.

\textit{Boundary conditions.}
The spin-flip sector determines which momenta to use
in $\mathsf K(z)$.
At the bond joining sites $L$ and $1$, the Jordan--Wigner transformation in
Eq.~\eqref{eq:JW} gives
\begin{equation}
 ib_La_1=i\eta X_LY_LZ_1=-\eta Z_LZ_1.
\end{equation}
In sector $\eta=p$, the bond $ib_La_{L+1}=Z_LZ_1$ and
the field $ia_{L+1}b_{L+1}=X_1$ therefore require
\begin{equation}
 a_{L+1}=-p a_1,\qquad b_{L+1}=-p b_1.
\end{equation}
These substitutions apply inside even products, since a
single Majorana changes parity.

With these signs, shifting the Majoranas one site to the
right sends each field and bond to the next one. It thus
implements the spin translation $\trans$ on the algebra
they generate. The allowed momenta satisfy $z^L=-p$.
In particular, periodic spins in the even sector give
antiperiodic Majoranas.

\textit{Construction and fusion rule.}
We first implement the transformation on the
antiperiodic modes by a unitary $V$,
\begin{equation}
 V\big(a(k),b(k)\big)V^\dagger
 =\big(a(k),b(k)\big)\mathsf K(z),
 \qquad z^L=-1 .
 \label{eq:KWunitary}
\end{equation}
Let $K$ be the corresponding real-space matrix.
Its $j$th column gives the image of $\chi_j$,
\begin{equation}
 V\chi_jV^\dagger=\sum_i K_{ij}\chi_i .
\end{equation}

To construct $V$, we use the fact that Majorana bilinears
generate rotations. For any real antisymmetric matrix $A$,
\begin{equation}
 \left[\frac14\sum_{i,j}A_{ij}\chi_i\chi_j,\chi_n\right]
 =\sum_i A_{in}\chi_i .
\end{equation}
Exponentiating the bilinear therefore implements $e^A$
on the Majoranas. We thus need a real antisymmetric $A$
such that $e^A=K$.

We can take $A=\log K$ using the principal logarithm.
Indeed, $K$ is real and orthogonal, and its momentum
blocks satisfy $\mathsf K(z)^2=z^{-1}\mathsf I$.
An eigenvalue $-1$ would require $z=1$, which the
antiperiodic boundary condition excludes. Hence the
principal logarithm is real and antisymmetric.

The resulting unitary $V$ commutes with $\eta$ because
its generator is bilinear. Projecting with
$\Pi_+=(1+\eta)/2$ gives the non-invertible KW operator
\begin{equation}
 \D=\sqrt2\,V\Pi_+
 =\frac{1+\eta}{\sqrt2}
 \exp\!\left[\frac14\sum_{i,j}(\log K)_{ij}\chi_i\chi_j\right]
 \label{eq:ringlog}
\end{equation}
up to an overall phase.

To fix the phase, recall that $\mathsf K(z)^2=z^{-1}\mathsf I$.
Conjugation by $V^2$ translates each even Majorana
product one site to the left. These products span the full
operator algebra in the even sector, so $V^2$ and
$\trans^{-1}$ differ there only by a phase. We choose
$V^2=\trans^{-1}$ on even states. With the normalization
in Eq.~\eqref{eq:ringlog}, we then recover the KW algebra
\begin{equation}
 \D^2=(1+\eta)\trans^{-1},\qquad
 \D^\dagger=\trans\D,\qquad \D\eta=\eta\D=\D .
 \label{eq:fusion}
\end{equation}

How does $\D$ act on a spin operator $O$ invariant under
spin flip? Since $O$ commutes with $\Pi_+$, we have
\begin{equation}
 \D O=(VOV^\dagger)\D .
\end{equation}
To compute $VOV^\dagger$, we expand $O$ in even products
of Majoranas and
apply the momentum-space KW transformation in Eq.~\eqref{eq:KWunitary} to
each factor. Only the
action of $VOV^\dagger$ in the even sector matters, since
$\D$ annihilates odd states.

\textit{Spin representation of $\D$.}
Each $2\times2$ block $(\log K)_r$ with rows
$(a_{j+r},b_{j+r})$ and columns $(a_j,b_j)$ determines
the Pauli strings with endpoints $j$ and $j+r$.
Up to the phase in Eq.~\eqref{eq:ringlog}, we have
\begin{equation}
 \D=\frac{1+\eta}{\sqrt2}
 \exp\!\left[\frac{i}{2}
 \sum_{r=0}^{L-1}\sum_{j=1}^{L-r} S_j(r)\right],
 \label{eq:spinD}
\end{equation}
where $S_j(0)=-(\log K)_0^{ab}X_j$ uses the upper-right
entry of the on-site block. For $r>0$,
\begin{equation}
 S_j(r)=(Z_{j+r},Y_{j+r})(\log K)_r
 \begin{pmatrix}-Y_j\\ Z_j\end{pmatrix}
 \prod_{m=1}^{r-1} X_{j+m}.
 \label{eq:spinstring}
\end{equation}
For example, the upper-right entry of $(\log K)_r$
multiplies $Z_jZ_{j+r}$ with an $X$ on each intervening site.

To evaluate these blocks directly from $u$ and $v$,
take $z=e^{ik}$ on the grid $z^L=-1$ with
$0<k<2\pi$ and $z^{1/2}=e^{ik/2}$. The principal logarithm is
\begin{equation}
 \log\mathsf K(z)=\frac{i}{2}(\pi-k)\mathsf I
 -\frac{i\pi}{2}z^{1/2}\mathsf K(z).
 \label{eq:blocklog}
\end{equation}
Only the second term depends on $u,v$. Its contribution
to $(\log K)_r$ is determined by the real coefficients
\begin{equation}
 \begin{pmatrix}\widetilde u_r\\\widetilde v_r\end{pmatrix}
 =-\frac{i}{L}\sum_k e^{ik(1/2-r)}
 \begin{pmatrix}u(e^{ik})\\v(e^{ik})\end{pmatrix}.
 \label{eq:spincoeff}
\end{equation}
In terms of the real-space coefficients in Eq.~\eqref{eq:imageb},
\begin{equation}
 \begin{pmatrix}\widetilde u_r\\\widetilde v_r\end{pmatrix}
 =\sum_{s\in\mathbb Z}
 \frac{1}{L\sin[\pi(s-r+1/2)/L]}
 \begin{pmatrix}u_s\\v_s\end{pmatrix},
 \label{eq:spinconvolution}
\end{equation}
with symmetric summation about $s=0$.
The on-site entry is $(\log K)_0^{ab}=\pi\widetilde u_0/2$.
For $1\le r<L$, the blocks are
\begin{equation}
 (\log K)_r=\frac{\pi}{2}\left[
 \frac{\mathsf I}{L\sin(\pi r/L)}
 +\begin{pmatrix}
 -\widetilde v_r&\widetilde u_r\\
 -\widetilde u_{-r}&\widetilde v_r
 \end{pmatrix}\right].
 \label{eq:logblocks}
\end{equation}

\section{Finite-range dual Hamiltonians}
\label{sec:general}

For a fixed deformed KW transformation, which finite-range
Hamiltonians $H$ have a finite-range dual
$H^{\mathrm{dual}}=\KW(H)$? We consider sums of translates
of spin-flip-invariant local terms on the infinite chain.
Under duality, a single term can acquire an infinite tail.
The dual Hamiltonian can still have finite range if these
tails cancel in the sum over translations.

When both Hamiltonians have finite range, we call them a
finite-range dual pair. Since applying $\KW$ twice translates
each term by one site, translation invariance gives
$\KW(H^{\mathrm{dual}})=H$. If $H^{\mathrm{dual}}=H$,
we call $H$ self-dual.

The duality remains exact on a ring
(Appendix~\ref{app:ringpairs}). We obtain $H_L$ and
$H_L^{\mathrm{dual}}$ by summing the local terms of $H$ and
$H^{\mathrm{dual}}$, respectively, over the $L$ translations
of the ring. If each term in both
Hamiltonians fits within $L$ consecutive sites, then
\begin{equation}
 \D H_L=H_L^{\mathrm{dual}}\D .
 \label{eq:pairintertwining}
\end{equation}
In particular, for a self-dual chain $[\D,H_L]=0$ on the
full spin Hilbert space.

\subsection{Hamiltonians quadratic in Majorana operators}
\label{sec:quadratic}

We write the most general translation-invariant
Hamiltonian quadratic in Majorana operators, up to an
additive constant, as
\begin{equation}
 H=\frac{i}{2}\sum_{j,r}
 (a_{j+r},b_{j+r})\mathsf H_r
 \begin{pmatrix}a_j\\ b_j\end{pmatrix}.
 \label{eq:matrixquadratic}
\end{equation}
Here the real $2\times2$ matrix $\mathsf H_r$ specifies
the couplings between Majoranas at sites $j+r$ and $j$.
For example, the upper-right entry of $\mathsf H_r$
multiplies $a_{j+r}b_j$, while the lower-left entry of
$\mathsf H_{-r}$ multiplies $b_j a_{j+r}$.
Since $b_j a_{j+r}=-a_{j+r}b_j$, only the difference
of these entries contributes. The same holds for
any two distinct Majoranas, so we choose
\begin{equation}
 \mathsf H_{-r}=-\mathsf H_r^{\mathsf T}.
 \label{eq:realantisym}
\end{equation}

To determine how duality acts on these couplings, we
Fourier transform the quadratic Hamiltonian in Eq.~\eqref{eq:matrixquadratic}. The sum
over $j$ pairs the first Majorana at momentum $k$ with
the second at $-k$, giving
\begin{equation}
 H=\frac{i}{2}\int_{-\pi}^{\pi}\frac{dk}{2\pi}
 (a(k),b(k))\mathsf H(z)
 \begin{pmatrix}a(-k)\\b(-k)\end{pmatrix}.
 \label{eq:momentumquadratic}
\end{equation}
The displacement $r$ of the first Majorana contributes
a factor $z^r$ with $z=e^{ik}$, so
\begin{equation}
 \mathsf H(z)=\sum_r z^r\mathsf H_r.
\end{equation}
The real-space antisymmetry in Eq.~\eqref{eq:realantisym} implies
\begin{equation}
 \mathsf H(z^{-1})^{\mathsf T}
 =-\sum_r z^{-r}\mathsf H_{-r}=-\mathsf H(z).
 \label{eq:momentumantisym}
\end{equation}

Under the Majorana transformation in Eq.~\eqref{eq:KWcolumns}, the row at
momentum $k$ in
Eq.~\eqref{eq:momentumquadratic} is multiplied on the right by $\mathsf K(z)$. The column at $-k$ is the
transpose of the corresponding row at $-k$, so it is
multiplied on the left by $\mathsf K(z^{-1})^{\mathsf T}$.
The coupling matrix of the dual Hamiltonian is therefore
\begin{equation}
 \begin{aligned}
 \mathsf H^{\rm dual}(z)
 &=\mathsf K(z)\mathsf H(z)\mathsf K(z^{-1})^{\mathsf T}\\
 &=\mathsf K(z)\mathsf H(z)\mathsf K(z)^{-1},
 \end{aligned}
 \label{eq:matrixquadraticdual}
\end{equation}
where the second equality uses the unitarity relation
in Eq.~\eqref{eq:KWcanonical}.

A finite-range Hamiltonian has only finitely many
nonzero coupling matrices $\mathsf H_r$. Its coupling
matrix $\mathsf H(z)$ is therefore a Laurent polynomial
in $z$. To find a finite-range dual pair, we seek
Laurent-polynomial matrices
$\mathsf H(z)$ for which $\mathsf K(z)\mathsf H(z)\mathsf K(z)^{-1}$
is also a Laurent polynomial.

A scalar coupling matrix $\mathsf H(z)=f(z)\mathsf I$ commutes
with every $\mathsf K(z)$. Thus any real Laurent polynomial $f$
with $f(z^{-1})=-f(z)$ gives a finite-range chain
that is self-dual for every $\mathsf K$. For example,
$f(z)=z^{-1}-z$ gives~\cite{fagotti2017}
\begin{equation}
 i\sum_j(a_j a_{j+1}+b_j b_{j+1})
 =\sum_j(Z_jY_{j+1}-Y_jZ_{j+1}).
\end{equation}

{\interlinepenalty=10000
For a given $\mathsf K$, we now ask two questions.
Can the duality preserve a finite-range quadratic
Hamiltonian whose coupling matrix is not proportional
to the identity? Can it exchange two distinct
finite-range quadratic Hamiltonians?\par}

\begin{table*}[t]
 \caption{Classification of $\mathsf K(z)$ by the dimension $d_{\mathsf K}$
 of the span of its entries over the field $\mathbb R(z)$ of real
 rational functions. The three functions in the third column span
 the same space.}
 \label{tab:quadraticpairs}
 \begin{ruledtabular}
 \begin{tabular}{clll}
 $d_{\mathsf K}$ & Ratios of nonzero entries & $u(z),u(z^{-1}),v(z)$ & Is $\mathsf K$ rational? \\
 \hline
 $1$ & All rational & Linearly dependent & Either possibility \\
 $2$ & Some nonrational & Linearly dependent & No \\
 $3$ & Some nonrational & Linearly independent & No \\
 \end{tabular}
 \end{ruledtabular}
\end{table*}

\begin{table*}[t]
 \caption{Finite-range Hamiltonians allowed by exponentially localized KW dualities.
 For quadratic Hamiltonians, $\mathsf H(z)$ is the matrix of Majorana
 couplings in momentum space. It is scalar if $\mathsf H(z)=f(z)\mathsf I$.
 The fifth column asks whether there is a finite-range dual pair
 containing a term of Majorana degree four or higher.
 The last column asks whether a gapped finite-range self-dual chain exists.}
 \label{tab:hamiltonians}
 \begin{ruledtabular}
 \begin{tabular}{cccccc}
& & \multicolumn{2}{c}{Hamiltonians quadratic in Majoranas} & & \\
 \cline{3-4}
 $d_{\mathsf K}$ & Rational $\mathsf K$ & Nonscalar self-dual $\mathsf H$ & Pairs with unequal Hamiltonians
 & \shortstack{Dual pair with\\higher-order terms} & \shortstack{Gapped\\self-dual chain} \\
 \hline
 $1$ & Yes & Yes & Yes & Yes & Yes \\
 $1$ & No  & Yes & Yes & No  & No \\
 $2$ & No  & No  & Yes & No  & No \\
 $3$ & No  & No  & No & No & No \\
 \end{tabular}
 \end{ruledtabular}
\end{table*}

Conjugation by $\mathsf K$ exchanges $\mathsf H$ and
$\mathsf H^{\rm dual}$, since $\mathsf K^2=z^{-1}\mathsf I$.
To separate the part invariant under duality
from the part that changes sign under duality, we define
\begin{align}
 \mathsf H_+&=\frac{\mathsf H+\mathsf H^{\rm dual}}{2},\\
 \mathsf H_-&=\frac{\mathsf H-\mathsf H^{\rm dual}}{2}.
\end{align}
It follows that
\begin{equation}
 \mathsf K\mathsf H_\pm\mathsf K^{-1}
 =\frac{\mathsf H^{\rm dual}\pm\mathsf H}{2}
 =\pm\mathsf H_\pm .
\end{equation}

For a finite-range dual pair, $\mathsf H_+$ and
$\mathsf H_-$ are Laurent-polynomial matrices with real coefficients.
Both inherit the antisymmetry of
Eq.~\eqref{eq:momentumantisym} because it holds for
$\mathsf H$ and $\mathsf H^{\rm dual}$ separately.
Combining antisymmetry with the two signs under conjugation
by $\mathsf K$, we obtain
\begin{align}
 \mathsf H_\pm(z^{-1})^{\mathsf T}&=-\mathsf H_\pm(z),
 \label{eq:pairantisym}\\
 [\mathsf K,\mathsf H_+]&=0,
 \label{eq:paircommute}\\
 \{\mathsf K,\mathsf H_-\}&=0.
 \label{eq:pairanticommute}
\end{align}

Conversely, any two Laurent-polynomial matrices $\mathsf H_\pm$
that have real coefficients and satisfy the three conditions in
Eqs.~\eqref{eq:pairantisym}--\eqref{eq:pairanticommute}
give a finite-range dual pair with coupling matrices
\begin{align}
 \mathsf H&=\mathsf H_++\mathsf H_-,\\
 \mathsf H^{\rm dual}&=\mathsf H_+-\mathsf H_-.
\end{align}
The Hamiltonian is self-dual precisely when
$\mathsf H_-=0$, in which case $\mathsf H=\mathsf H_+$.
Thus a nonscalar self-dual coupling matrix requires
a nonscalar $\mathsf H_+$, while two distinct Hamiltonians
require a nonzero $\mathsf H_-$.

The commutator and anticommutator in
Eqs.~\eqref{eq:paircommute} and~\eqref{eq:pairanticommute}
are linear in the entries of
\begin{equation}
 \mathsf K(z)=\begin{pmatrix}
 -v(z)&u(z)\\ z^{-1}u(z^{-1})&v(z)
 \end{pmatrix}.
\end{equation}
Since $z^{-1}$ is a Laurent polynomial, these equations
give linear relations among $u(z),u(z^{-1})$, and $v(z)$
with Laurent-polynomial coefficients. We can equally well test linear dependence
over the field $\mathbb R(z)$ of real rational functions,
since multiplying a relation by the product of its
denominators gives polynomial coefficients. We define
\begin{equation}
 d_{\mathsf K}=\dim_{\mathbb R(z)}
 \operatorname{span}_{\mathbb R(z)}
 \{u(z),u(z^{-1}),v(z)\}.
\end{equation}

\textit{Self-dual Hamiltonians.}
A nonscalar $\mathsf H_+$ commuting with $\mathsf K$ exists
exactly when all ratios of nonzero entries of $\mathsf K$
are rational functions of $z$. Equivalently, a single
nonzero entry spans all the entries over $\mathbb R(z)$,
so $d_{\mathsf K}=1$.

\textit{Distinct dual Hamiltonians.}
A nonzero $\mathsf H_-$ anticommuting with $\mathsf K$
exists exactly when there is at least one nontrivial
linear relation among $u(z),u(z^{-1}),v(z)$ over
$\mathbb R(z)$, or equivalently $d_{\mathsf K}\le2$
(Appendix~\ref{app:quadraticpairs}). Thus for $d_{\mathsf K}=2$ duality
can exchange distinct Hamiltonians even though every
self-dual coupling matrix is scalar.

For $d_{\mathsf K}=1$, the ratios of nonzero entries of $\mathsf K$
are rational, but the entries themselves need not be
(Table~\ref{tab:quadraticpairs}). This distinction matters for
interactions of degree four and above, which require the entries
themselves to be rational (Table~\ref{tab:hamiltonians}).

\begin{figure}[!ht]
 \centering
 \includegraphics[width=\columnwidth]{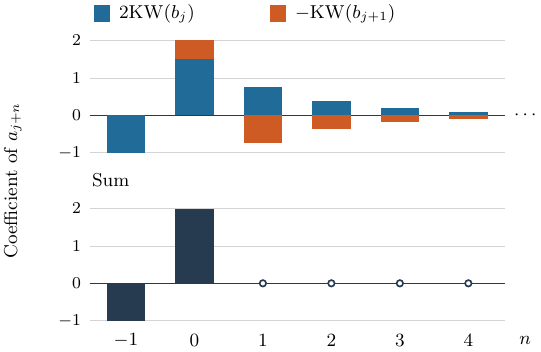}
 \caption{For $v=0$ and
 $u(z)=(2-z^{-1})/(2-z)$,
 $\KW(2b_j-b_{j+1})=2a_j-a_{j-1}$.
 The upper panel shows how much $2\KW(b_j)$ and
 $-\KW(b_{j+1})$ each contribute to the coefficient of
 $a_{j+n}$. At $n=0$ they add to
 $3/2+1/2=2$. For $n\ge1$ they are equal and opposite.
 The lower panel shows the sum, with open circles marking zeros.}
 \label{fig:localitymechanism}
\end{figure}

\subsection{Interactions of degree four and above}
\label{sec:generalinteractions}

A single Majorana can have a dual with an infinite tail.
To construct finite-range interactions, we seek finite
real linear combinations $a'_j,b'_j$ of Majoranas that
transform under the deformed duality just as $a_j,b_j$
do under ordinary KW duality,
\begin{equation}
 \KW(b'_j)=a'_j,\qquad \KW(a'_j)=b'_{j-1}.
 \label{eq:halftranslation}
\end{equation}
Since applying KW twice translates by one site, it suffices
to find $b'_j$ whose dual also has finite support.

Setting $\chi'_{2j-1}=a'_j$ and $\chi'_{2j}=b'_j$ turns
Eq.~\eqref{eq:halftranslation} into a shift by one index.
We Fourier transform in this index to diagonalize the shift.
Two steps correspond to one spin site, so we set
$\xi^2=z=e^{ik}$. Grouping the two terms at each site gives
\begin{equation}
 \begin{aligned}
 \chi'(\xi)&=\sum_n \xi^{-n}\chi'_n\\
 &=\sum_j \xi^{-2j}(b'_j+\xi a'_j)\\
 &=b'(k)+\xi a'(k).
 \end{aligned}
 \label{eq:generatorcolumns}
\end{equation}
The shift $\KW(\chi'_n)=\chi'_{n-1}$ now reads
\begin{equation}
\KW(\chi'(\xi))=\xi^{-1}\chi'(\xi).
\label{eq:shiftchi}
\end{equation}

To find the coefficients of the original Majoranas in
$b'_j$ and $a'_j$, write
\begin{equation}
 \chi'(\xi)=F(\xi)a(k)+G(\xi)b(k).
 \label{eq:sequenceexpansion}
\end{equation}
By Eq.~\eqref{eq:generatorcolumns}, the even and odd powers of
$\xi$ encode $b'_j$ and $a'_j$, respectively. Both have finite
support exactly when $F$ and $G$ are real Laurent polynomials.

Applying KW to Eq.~\eqref{eq:sequenceexpansion} gives
\begin{equation}
 \KW(\chi'(\xi))=F\KW(a(k))+G\KW(b(k)).
 \label{eq:kwsequence}
\end{equation}
Using Eq.~\eqref{eq:matrixKW} and comparing the coefficients
of $a(k)$ and $b(k)$ in Eqs.~\eqref{eq:shiftchi} and~\eqref{eq:kwsequence} gives
\begin{equation}
\mathsf K(\xi^2)
\begin{pmatrix}F\\G\end{pmatrix}
=
\xi^{-1}
\begin{pmatrix}F\\G\end{pmatrix}.
 \label{eq:seqeigen}
\end{equation}
Since $u$ is not identically zero, the first row of
Eq.~\eqref{eq:seqeigen} gives
\begin{equation}
 \frac{G(\xi)}{F(\xi)}=\frac{\xi^{-1}+v(\xi^2)}{u(\xi^2)}.
 \label{eq:generatorratio}
\end{equation}
The second row follows from $\mathsf K(\xi^2)^2=\xi^{-2}\mathsf I$.

For rational $\mathsf K$, the right-hand side of
Eq.~\eqref{eq:generatorratio} is rational in $\xi$. Writing
it in lowest terms gives the required Laurent polynomials
$F$ and $G$ as the denominator and numerator, respectively.
Conversely, a nonzero pair with finite support implies
that $\mathsf K$ is rational (Appendix~\ref{app:necessity}).

Since $F$ and $G$ are coprime, every Laurent-polynomial
solution has the form $(hF,hG)$ for some Laurent polynomial
$h(\xi)=\sum_r h_r\xi^r$. Multiplication by $\xi^r$ shifts
$\chi'_n$ to $\chi'_{n+r}$. Thus the single sequence obtained
from the reduced fraction generates all others as finite
linear combinations $\sum_r h_r\chi'_{n+r}$.

For example, the duality in Fig.~\ref{fig:localitymechanism}
has $u(z)=(2-z^{-1})/(2-z)$ and $v(z)=0$.
The formula for $G/F$ in Eq.~\eqref{eq:generatorratio} gives
\begin{equation}
 \frac{G(\xi)}{F(\xi)}=\frac{\xi^{-1}}{u(\xi^2)}
 =\frac{2-\xi^2}{2\xi-\xi^{-1}} .
\end{equation}
The numerator gives $b'_j=2b_j-b_{j+1}$ and the denominator
gives $a'_j=2a_j-a_{j-1}$. The figure shows how the tails of
$2\KW(b_j)$ and $-\KW(b_{j+1})$ cancel.

\textit{Exchange of couplings.}
We now form interactions from the sequence obtained
from the reduced fraction. In any product of an even
number of primed variables, the Jordan--Wigner strings
cancel to the left of all the Majoranas, leaving a local
spin operator.

\begin{samepage}
For a product of $2m\ge4$ factors starting at $n$, specify
their positions by offsets $0=r_1<\cdots<r_{2m}$. We take
the Hermitian part of the ordered product with phase $i^m$,
\begin{equation}
 O_n(r_1,\ldots,r_{2m})=\frac12\left(
 i^m\prod_{\ell=1}^{2m}\chi'_{n+r_\ell}+\mathrm{H.c.}\right).
 \label{eq:localproduct}
\end{equation}
\end{samepage}
The adjoint reverses the order of the factors.
Unlike the original Majoranas, distinct primed variables
need not anticommute because their supports can overlap.
Restoring the original order can therefore produce
lower-degree terms and constants, which we retain.

Translation by one spin site moves the starting position by
two. Thus products starting with $a'_j$ (odd) and those
starting with $b'_j$ (even) form separate translation sums.
For each choice of offsets we assign them independent real
couplings,
\begin{equation}
 J_{\mathrm{odd}}\sum_j O_{2j-1}
 +J_{\mathrm{even}}\sum_j O_{2j}.
 \label{eq:allinteractions}
\end{equation}
Since $\KW(\chi'_n)=\chi'_{n-1}$, duality takes $O_{2j}$ to
$O_{2j-1}$ and $O_{2j-1}$ to $O_{2(j-1)}$. It thus exchanges
the two sums and hence their couplings. Equal couplings give a self-dual interaction.

\textit{Existence and completeness.}
For rational $\mathsf K$, we can construct a self-dual
interaction of any even degree $2m\ge4$. Take $2m$ consecutive
primed variables and set $J_{\mathrm{odd}}=J_{\mathrm{even}}=1$
in Eq.~\eqref{eq:allinteractions}. The degree-$2m$ terms
survive the sum over translations (Appendix~\ref{app:complete}).
Conversely, any finite-range dual pair containing a term
of degree four or higher requires rational $\mathsf K$
(Appendix~\ref{app:necessity}).

For rational $\mathsf K$, the construction is complete.
Given a finite-range dual pair, we can choose a finite
sum of interactions of the form~\eqref{eq:allinteractions}
with independent offsets and couplings. We subtract these
interactions from $H$, including all lower-degree terms
they generate, and subtract their KW transforms from
$H^{\rm dual}$. What remains is a quadratic dual pair
and a common additive constant. This holds even if the
long-range contributions to the dual cancel only after
summing over translations (Appendix~\ref{app:complete}).

\section{Locality of the change of spin basis}
\label{sec:KWbasis}

Could the deformed KW transformations simply be
ordinary KW duality written in a different spin basis?
If the change of basis were a finite-depth local
unitary circuit, it would map every finite-range Hamiltonian
to another finite-range Hamiltonian. An exponentially localized
change of basis, however, can introduce interactions
of arbitrarily long range.

We now show that every deformation of Sec.~\ref{sec:setting}
is unitarily equivalent to ordinary KW duality through an
exponentially localized change of spin basis. A finite-depth
circuit suffices precisely when the entries of $\mathsf K$
are Laurent polynomials.

To construct the change of spin basis, we first change the
Majorana basis (Appendix~\ref{app:comparison}).
On even products of Majoranas,
a spin unitary implements this change on a ring and a
finite-time spin evolution $\mathcal U$ implements it on the
infinite chain (Appendix~\ref{app:KWbasis}). Both act on all
spin operators and commute with spin flip. On even spin
observables of the infinite chain,
\begin{equation}
 \KW=\mathcal U\circ\KW_0\circ\mathcal U^{-1}.
\end{equation}

How far can $\mathcal U$ and $\mathcal U^{-1}$ spread a local
spin operator? This question applies also to operators
that are odd under spin flip.
A quantum cellular automaton (QCA) enlarges the support
by at most a fixed distance~\cite{gross2012index}. A finite-depth
circuit with bounded-range gates has this property, but the QCA
condition does not require such a circuit decomposition.
For exponential localization, consider a unit-norm operator $O$
on an interval $I$. Both $\mathcal U(O)$ and $\mathcal U^{-1}(O)$
must admit approximations on $I$ enlarged by $r$ sites at each
end with operator-norm error at most $C|I|e^{-\mu r}$.
The constants $C,\mu>0$ are independent of $O$, $I$ and $r$.

\begin{table}[ht]
\caption{Changes of spin basis that restore ordinary KW duality.
FDLU denotes a finite-depth local unitary circuit and QCA a
quantum cellular automaton. The last column allows exponentially
decaying tails. Analyticity refers to an annulus containing the
unit circle.}
\label{tab:KWbasis}
\begin{ruledtabular}
\begin{tabular}{lccc}
$\mathsf K(z)$ & FDLU & QCA & Exponential tails \\
\hline
Laurent polynomial & Yes & Yes & Yes \\
Other rational & No & No & Yes \\
Analytic, nonrational & No & No & Yes \\
\end{tabular}
\end{ruledtabular}
\end{table}

The interactions generating $\mathcal U$ decay exponentially
with their range. The Lieb--Robinson bound then gives
exponential localization for both the evolution and its inverse.

When the entries of $\mathsf K$ are Laurent polynomials,
a finite-depth circuit suffices (Table~\ref{tab:KWbasis}).
The change of basis then factors into finitely many
steps (Appendix~\ref{app:KWbasis}).
Each step rotates the pairs $(a_{j+r},b_j)$ for all $j$
at fixed $r$. These rotations commute because no two pairs
share a Majorana. Each gate acts on the spin interval
between $j$ and $j+r$, so we can group the gates by
$j$ modulo $|r|+1$ and perform each group in parallel.

A QCA cannot implement the change of basis if either
$u_j$ or $v_j$ has an infinite tail. Indeed, if $\mathcal U$
were a QCA, then
\begin{equation}
 \KW(X_0)=\mathcal U\bigl(\KW_0(\mathcal U^{-1}(X_0))\bigr)
\end{equation}
would have finite support. Both $\mathcal U$ and its inverse
enlarge the support by at most a fixed distance, and ordinary
KW extends an even operator by at most one site at each end.

To see why the tails cannot cancel in $\KW(X_0)$, consider
its commutator with $a_j$. An even spin operator supported
on an interval commutes with every $a_j$ outside it, since
it is a sum of even products of Majoranas in that interval.

\begin{samepage}
The first row of $\mathsf K(z)$ in Eq.~\eqref{eq:matrixKW}
is $(-v(z),u(z))$. The coefficients of $z^j$ in this row,
$-v_j$ and $u_j$, multiply $a_j$ in $\KW(a_0)$ and
$\KW(b_0)$, respectively. Using $X_0=ia_0b_0$, we obtain
\begin{equation}
 \begin{aligned}
 {[\KW(X_0),a_j]}
 &=i\KW(a_0)\{\KW(b_0),a_j\}\\
 &\quad-i\{\KW(a_0),a_j\}\KW(b_0)\\
 &=2i\bigl[u_j\KW(a_0)+v_j\KW(b_0)\bigr].
 \end{aligned}
\end{equation}\par
\end{samepage}
The two Majoranas $\KW(a_0)$ and $\KW(b_0)$ anticommute
and square to the identity. Hence
\begin{equation}
 \tfrac14\|[\KW(X_0),a_j]\|^2=u_j^2+v_j^2 .
 \label{eq:localitycommutator}
\end{equation}
Finite support of $\KW(X_0)$ thus forces both $u_j$ and
$v_j$ to vanish for large $|j|$, making every entry of
$\mathsf K$ a Laurent polynomial. The same identity bounds
$|u_j|$ and $|v_j|$ by half the commutator norm. Thus
an exponentially localized change of basis forces both
coefficients to decay exponentially (Appendix~\ref{app:KWbasis}).

For rational $\mathsf K$, a single change of basis maps
every finite-range dual pair to a finite-range pair related
by ordinary KW duality. This holds even when individual
spin operators acquire infinite tails. For interactions of degree four
and above, Sec.~\ref{sec:generalinteractions} reduces the
problem to showing that $a'_j,b'_j$ have finite support
in the new Majorana basis.

Choose $a'_j,b'_j$ from the reduced fraction $G/F$ in
Eq.~\eqref{eq:generatorratio}. At each momentum their
coefficient vectors in the $(a(k),b(k))$ basis are
orthogonal and have the same nonzero length. We need
to normalize them so that the primed variables remain
finite combinations of the normalized Majoranas.
This is possible because the common length is $|q(z)|$
for a real polynomial $q$ (Appendix~\ref{app:comparison}).
Dividing both vectors by $q(z)$ makes them orthonormal.
The resulting canonical Majoranas are
\begin{equation}
 \widetilde a(k)=\frac{a'(k)}{q(z)},\qquad
 \widetilde b(k)=\frac{b'(k)}{q(z)} .
\end{equation}
Since we divide both variables by the same function,
the KW transformation still acts as
\begin{equation}
 \widetilde b(k)\longmapsto\widetilde a(k)
 \longmapsto z^{-1}\widetilde b(k).
\end{equation}

Dividing by $q(z)$ can give the canonical Majoranas
infinite tails. To express the interactions in the new basis,
we use the inverse relations,
\begin{equation}
 a'(k)=q(z)\widetilde a(k),\qquad
 b'(k)=q(z)\widetilde b(k).
\end{equation}
Each power of $z$ translates a Majorana by a fixed number of
sites. Since $q$ is a polynomial, each primed variable
and hence every product of them has finite support in the
new basis.

For the quadratic terms, the coupling matrices $\mathsf H$
and $\mathsf H^{\rm dual}$ remain Laurent polynomials in the
new basis (Appendix~\ref{app:paircomparison}).

Even after normalization, we are free to shift the sequence of
Majoranas and to change the sign of every other Majorana.
Both operations preserve finite range and leave the KW action
on even products unchanged.

On a ring, we use this freedom to ensure that the change of
basis preserves spin-flip parity (Appendix~\ref{app:basis}).
On sufficiently large rings, a single unitary $U_{\mathsf K,L}$
then takes both Hamiltonians to the ordinary KW basis by
$H_L\mapsto U_{\mathsf K,L}^\dagger H_L U_{\mathsf K,L}$.
This unitary preserves the spectrum of each Hamiltonian in
each parity sector. The KW relation
$\D H_L=H_L^{\rm dual}\D$ in Eq.~\eqref{eq:pairintertwining}
guarantees equal spectra for the two Hamiltonians only
in the even sector, since $\D$ annihilates odd states.

\section{Spectral gap and ground-state degeneracy}
\label{sec:gsconstraints}

Ordinary KW symmetry is compatible with both the
critical Ising chain and a gapped phase in which
ordered and disordered ground states coexist.
Do all deformed KW symmetries retain these two
possibilities?

Section~\ref{sec:general} shows that a nonrational $\mathsf K$
excludes all finite-range interactions beyond quadratic
order in the Majoranas. We now show that self-duality
also forces the remaining quadratic Hamiltonians to
be gapless. We then show that a gapped finite-range
self-dual chain exists if and only if $\mathsf K$ is rational. For each such symmetry
we construct a chain with exactly three ground states on
every sufficiently large ring.

More generally, the ground states can split in energy on
a finite ring. We call a chain gapped if its lowest $m(L)$
levels, counted with multiplicity, have splittings that
vanish as $L$ grows, while the gap to the next level stays
bounded away from zero. We require $m(L)$ to remain
bounded but allow it to depend on the ring length $L$.

\textit{Why self-dual quadratic Majorana chains are gapless.}
To rule out a gap, it suffices to examine the modes near
zero momentum.

At zero momentum, KW reverses the sign of the only
independent quadratic coupling. At $z=1$, the KW matrix in
Eq.~\eqref{eq:matrixKW} is symmetric. The antisymmetry condition
in Eq.~\eqref{eq:momentumantisym} leaves only one parameter $h$ in
$\mathsf H(1)$. Explicitly,
\begin{equation}
 \mathsf K(1)=\begin{pmatrix}-v(1)&u(1)\\u(1)&v(1)\end{pmatrix},
 \qquad \mathsf H(1)=h\mathsf J,\quad
 \mathsf J=\begin{pmatrix}0&1\\-1&0\end{pmatrix}.
\end{equation}
Multiplying $\mathsf K(1)$ by $\mathsf J$ gives
\begin{equation}
 \mathsf K(1)\mathsf J
 =\begin{pmatrix}-u(1)&-v(1)\\-v(1)&u(1)\end{pmatrix}
 =-\mathsf J\mathsf K(1).
 \label{eq:zeroanti}
\end{equation}
A self-dual quadratic chain must therefore satisfy
\begin{equation}
 \mathsf H(1)=\mathsf K(1)\mathsf H(1)\mathsf K(1)^{-1}
 =-\mathsf H(1).
\end{equation}
Thus $\mathsf H(1)=0$. Since $\mathsf H(z)$ is a Laurent
polynomial, $\|\mathsf H(e^{ik})\|=O(|k|)$ near zero momentum.

On a ring, each momentum pair $(k,-k)$ with $0<k<\pi$
gives two fermion modes. Reversing both occupations
preserves spin-flip parity and costs at most
$4\|\mathsf H(e^{ik})\|$. As the ring grows, arbitrarily
many such pairs approach zero momentum.
Thus arbitrarily many orthogonal states approach the ground
energy (Appendix~\ref{app:quadraticgap}).

\textit{Ground-state degeneracy.}
How many ground states can a gapped self-dual chain have?
The change of basis in Sec.~\ref{sec:KWbasis} reduces this
question to ordinary KW duality. On a ring it gives
\begin{equation}
 H'_L=U_{\mathsf K,L}^\dagger H_L U_{\mathsf K,L},
 \qquad [\D_0,H'_L]=0 .
\end{equation}
Unitarity gives identical spectra, including multiplicities,
so the two chains have the same $m(L)$ at each sufficiently
large $L$. Moreover, the gap requires $\mathsf K$ to be
rational. Thus $H'_L$ also has finite range independent
of $L$ (Appendix~\ref{app:paircomparison}).

For ordinary KW symmetry, Seiberg \emph{et al.}~\cite[Sec.~4.2]{seibergseifnashrishao}
argue that each spin-flip-invariant pure ground state on the
infinite chain is accompanied by two ordered ground states
exchanged by spin flip. If translation symmetry is unbroken,
all three are compatible with every ring length. Hence
$m(L)$ is a multiple of three for both $H'_L$ and $H_L$.

When translation symmetry is broken, the ring length
matters. Appendix~\ref{app:odd} gives a gapped self-dual
chain with three ground states on even rings and one on
odd rings. The two N\'eel states fit only on even rings.

\textit{Construction.}
For rational $\mathsf K$, choose the sequence $\chi'_n$
from the reduced fraction $G/F$ in Eq.~\eqref{eq:generatorratio}
and normalize it so that $(\chi'_n)^2=1$.
With $u(-1)=\pm1$, define the projectors
\begin{equation}
 P_n=\tfrac12[1-u(-1)i\chi'_n\chi'_{n+1}].
\end{equation}
Choose a fixed odd separation $r$ large enough that
$P_n$ and $P_{n+r}$ commute for every $n$. Then set
\begin{equation}
 H_{\mathsf K}=\sum_{n=1}^{2L}P_nP_{n+r}.
\end{equation}
Since $\D P_n=P_{n-1}\D$, we have
$[\D,H_{\mathsf K}]=0$.
For ordinary KW duality, $r=3$ gives the frustration-free
point of the O'Brien--Fendley model~\cite{obrienfendley}
up to a shift and an overall energy scale.
Appendix~\ref{app:construction} proves that $H_{\mathsf K}$
has a uniform gap above exactly three ground states on
sufficiently large rings.

\begin{figure*}[t]
 \centering
 \includegraphics[width=\textwidth]{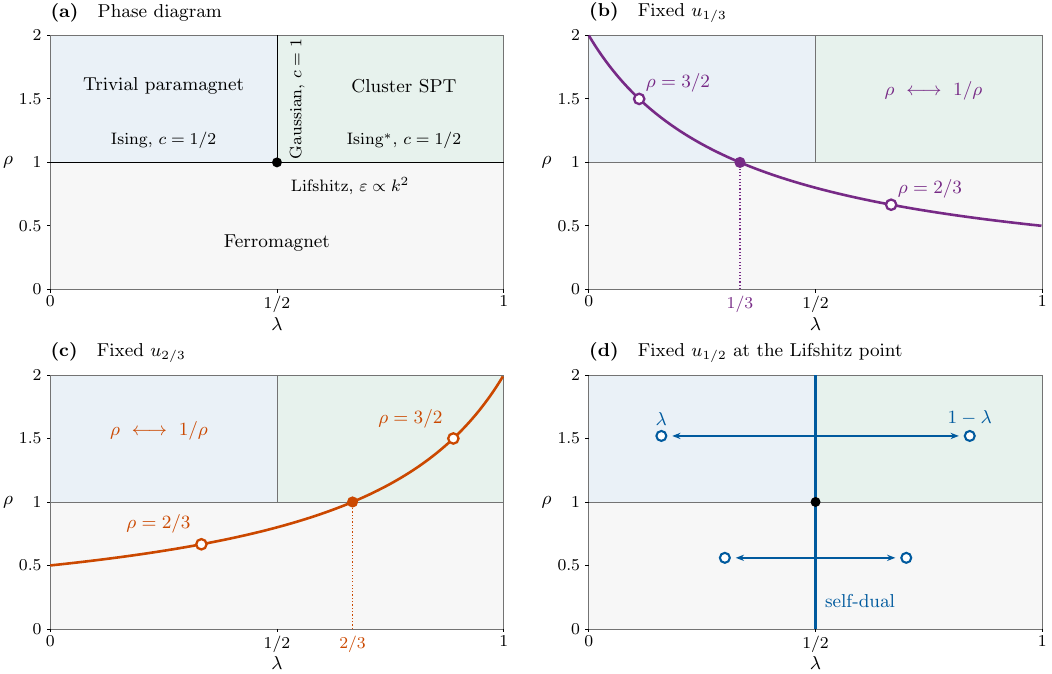}
 \caption{(a) Phase diagram of the transverse-field Ising chain with a cluster interaction~\cite{verresen,yuli2024,niu2012}.
 The coefficients of $X_j$, $Z_jZ_{j+1}$, and $Z_jX_{j+1}Z_{j+2}$ are $-\rho(1-\lambda)$, $-1$, and $\rho\lambda$, respectively.
 The two Ising branches meet at the Lifshitz point (black dot).
 Ising$^*$ borders the cluster symmetry-protected topological (SPT) phase.
 (b,c) Each point on $\rho=1$ is self-dual for a different phase factor
 $u_\lambda$ in $\KW(b(k))=u_\lambda(z)a(k)$.
 Fixing $u=u_{\lambda_0}$ at $\lambda_0=1/3$ or $2/3$ (filled dot)
 gives the curve along which the Hamiltonians have finite-range duals.
 Open circles mark a dual pair at $\rho=3/2$ and $2/3$ in each panel.
 Dividing the dual Hamiltonian by $\rho$ restores the unit Ising coupling.
 (d) The KW transformation at the Lifshitz point pairs
 $\lambda$ with $1-\lambda$ at every $\rho$ without rescaling.
 The line $\lambda=1/2$ is self-dual. At $\rho=0$ all $\lambda$ give the same Hamiltonian.}
 \label{fig:phase_diagram}
\end{figure*}

\section{Hidden KW duality and symmetry in the transverse-field Ising chain with a cluster interaction}
\label{sec:limits}
\label{sec:lifshitz}

We consider the transverse-field Ising chain with a $ZXZ$
cluster interaction~\cite{kopp2005},
\begin{equation}
 \begin{split}
 H_{\rho,\lambda}=\sum_j\Bigl[&-\rho(1-\lambda)X_j-Z_jZ_{j+1}\\
 &+\rho\lambda Z_jX_{j+1}Z_{j+2}\Bigr],
 \end{split}
 \label{eq:yulispin}
\end{equation}
with $\rho\ge0$ and $0\le\lambda\le1$. We set the Ising
coupling to unity. The parameter $\rho$ sets the overall
strength of the transverse field and the cluster interaction,
while $\lambda$ interpolates between them.

Figure~\ref{fig:phase_diagram}(a) shows the phase diagram.
Along $\rho=1$, two critical branches with the same bulk
Ising conformal field theory~\cite{verresen} meet at
$\lambda=1/2$, a Lifshitz point with quadratic
dispersion~\cite{yuli2024,divakaran2007,niu2012}.

In the Jordan--Wigner basis
$a_j=(\prod_{m<j}X_m)Z_j$, $b_j=(\prod_{m<j}X_m)Y_j$,
the coupling matrix of $H_{\rho,\lambda}$ in
Eq.~\eqref{eq:momentumquadratic} is
\begin{equation}
 \begin{aligned}
 \mathsf H_{\rho,\lambda}(z)&=
 \begin{pmatrix}
 0 & h(z)\\
 -h(z^{-1}) & 0
 \end{pmatrix},\\
 h(z)&=-\rho(1-\lambda)+z-\rho\lambda z^2 .
 \end{aligned}
 \label{eq:isingHk}
\end{equation}
We use this matrix to construct a KW symmetry at each
point on $\rho=1$ and to determine which other Hamiltonians
in the phase diagram the same transformation relates.

\subsection{The two Ising critical branches}

Ordinary KW exchanges fields and bonds. Writing the cluster
term as $(Z_jZ_{j+1})(Z_{j+1}Z_{j+2})X_{j+1}$, we see that
it maps to $X_jX_{j+1}Z_jZ_{j+1}=-Y_jY_{j+1}$,
a coupling absent from this chain. Can we deform KW duality
so that $H_{1,\lambda}$ is self-dual at each point on the
two Ising branches?

At $\rho=1$, the upper-right entry in Eq.~\eqref{eq:isingHk}
has a factor $z-1$. The coupling matrix
$\mathsf H(z)\equiv\mathsf H_{1,\lambda}(z)$ takes the form
\begin{equation}
 \mathsf H(z)=(z-1)
 \begin{pmatrix}
 0&1-\lambda-\lambda z\\
 z^{-1}(1-\lambda-\lambda z^{-1})&0
 \end{pmatrix}.
 \label{eq:isingmatrix}
\end{equation}

Since Eq.~\eqref{eq:matrixquadraticdual} gives
$\mathsf H^{\rm dual}=\mathsf K\mathsf H\mathsf K^{-1}$, we seek
$\mathsf K(z)$ satisfying $[\mathsf K(z),\mathsf H(z)]=0$.
We first set aside the scalar factor $z-1$ in Eq.~\eqref{eq:isingmatrix}.
The remaining matrix commutes with $\mathsf H(z)$.
To obtain $\mathsf K(z)$, we divide both columns by their
common norm $|1-\lambda-\lambda z|$. The second column
is $(u,v)^{\mathsf T}$ by Eq.~\eqref{eq:matrixKW}, so
\begin{equation}
 u(z)=u_\lambda(z)=\frac{1-\lambda-\lambda z}{|1-\lambda-\lambda z|},
 \qquad v(z)=0 .
 \label{eq:lambdaunitphase}
\end{equation}
The denominator vanishes only at $\lambda=1/2$, $z=1$.
The two columns of the transformation matrix
\begin{equation}
 \mathsf K(z)=
 \begin{pmatrix}
 0&u_\lambda(z)\\
 z^{-1}u_\lambda(z^{-1})&0
 \end{pmatrix}
 \label{eq:filteraction}
\end{equation}
give the Majorana exchange
\begin{equation}
 a(k)\mapsto z^{-1}u_\lambda(z^{-1})b(k),\qquad
 b(k)\mapsto u_\lambda(z)a(k).
\end{equation}

Since the coupling matrix is proportional to $\mathsf K$,
the duality rule~\eqref{eq:matrixquadraticdual} gives
\begin{equation}
 \begin{aligned}
 \mathsf H(z)&=(z-1)|1-\lambda-\lambda z|\,\mathsf K(z),\\
 \mathsf H^{\rm dual}(z)&=\mathsf K(z)\mathsf H(z)\mathsf K(z)^{-1}
 =\mathsf H(z).
 \end{aligned}
\end{equation}

\begin{samepage}
On either Ising branch, $v=0$ gives $\widetilde v_r=0$.
The upper-right entry of $(\log K)_r$ in Eq.~\eqref{eq:logblocks}
is $\pi\widetilde u_r/2$. For $z=e^{ik}$ with $z^L=-1$
and $0<k<2\pi$, the Fourier sum in Eq.~\eqref{eq:spincoeff} gives
\begin{equation}
 \widetilde u_r=-\frac{i}{L}\sum_k z^{1/2-r}
 \frac{1-\lambda-\lambda z}{|1-\lambda-\lambda z|}.
 \label{eq:isingD}
\end{equation}\par
\end{samepage}

\begin{samepage}
Fix the KW transformation at a point $(\lambda_0,1)$ on
either Ising branch, with $0<\lambda_0<1$ and $\lambda_0\ne1/2$.
Which other points in Fig.~\ref{fig:phase_diagram}(a) does
this same transformation connect?\par
\end{samepage}

With $u=u_{\lambda_0}$, the upper-right entry of
$\mathsf K\mathsf H_{\rho,\lambda}\mathsf K^{-1}$ follows
from the duality rule in Eq.~\eqref{eq:matrixquadraticdual}
and the coupling matrix in Eq.~\eqref{eq:isingHk},
\begin{equation}
 h^{\rm dual}(z)=-z\,
 \frac{1-\lambda_0-\lambda_0 z}{1-\lambda_0-\lambda_0 z^{-1}}
 h(z^{-1}).
 \label{eq:clusterdual}
\end{equation}
The dual has finite range precisely when $h(z^{-1})$
cancels the pole at $z=\lambda_0/(1-\lambda_0)$.
Solving $h((1-\lambda_0)/\lambda_0)=0$ for $\rho$ gives
the curve
\begin{equation}
 \rho=\frac{\lambda_0(1-\lambda_0)}
 {\lambda_0^2(1-\lambda)+(1-\lambda_0)^2\lambda}
 \label{eq:dualcurve}
\end{equation}
shown in Fig.~\ref{fig:phase_diagram}(b,c) for two choices of
$\lambda_0$.

To see which points on the curve are dual, we use the
factorization
\begin{equation}
 \begin{aligned}
 h(z)&=(1-\lambda_0-\lambda_0 z)(-s+rz),\\
 s&=\frac{\rho(1-\lambda)}{1-\lambda_0},\qquad
 r=\frac{\rho\lambda}{\lambda_0}.
 \end{aligned}
\end{equation}
Substituting this factorization into the duality rule for $h$ in
Eq.~\eqref{eq:clusterdual} interchanges $s$ and $r$.
Let $X$, $ZZ$, and $ZXZ$ denote the sums of the corresponding
Pauli strings over all lattice translations. In spin variables,
the coefficients $s$ and $r$ multiply the two combinations
that KW exchanges,
\begin{equation}
 \underbrace{-(1-\lambda_0)X-\lambda_0 ZZ}_{H_X}
 \longleftrightarrow
 \underbrace{-(1-\lambda_0)ZZ+\lambda_0 ZXZ}_{H_{ZXZ}} .
 \label{eq:spinexchange}
\end{equation}
Thus on the curve in Eq.~\eqref{eq:dualcurve},
\begin{equation}
 H_{\rho,\lambda}=sH_X+rH_{ZXZ}
 \ \overset{\KW}{\longmapsto}\ rH_X+sH_{ZXZ}.
\end{equation}
At $(\lambda,\rho)=(\lambda_0,1)$ both weights equal one.

With the Ising coupling normalized to unity, KW maps
$\rho$ to $1/\rho$ along the curve [Fig.~\ref{fig:phase_diagram}(b,c)].
It pairs points in the ferromagnetic
phase with points in the paramagnetic phase for $\lambda_0<1/2$
and in the cluster SPT phase for $\lambda_0>1/2$.

Off the curve, matching the field and cluster couplings
of $H_{\rho,\lambda}$ with $sH_X+rH_{ZXZ}$ leaves a nonzero
multiple of $ZZ$.

For the Ising bonds alone, set $h(z)=-z$ in the duality
rule~\eqref{eq:clusterdual}. As above, each Pauli string
denotes the sum over its lattice translations.
For $\lambda_0<1/2$, with $q=\lambda_0/(1-\lambda_0)$, we obtain
\begin{equation}
 \begin{aligned}
 ZZ\longmapsto{}&q\,ZZ+(1-q^2)\bigl(X-q\,YY\\
 &\qquad{}-q^2YXY-q^3YXXY-\cdots\bigr).
 \end{aligned}
\end{equation}
For $\lambda_0>1/2$, with $q=(1-\lambda_0)/\lambda_0$, we obtain
\begin{equation}
 \begin{aligned}
 ZZ\longmapsto{}&q\,ZZ-(1-q^2)\bigl(ZXZ\\
 &\qquad{}+q\,ZXXZ+q^2ZXXXZ+\cdots\bigr).
 \end{aligned}
\end{equation}
In both tails, each additional $X$ multiplies the coefficient
by $q$, with $0<q<1$. Since the dual of
$sH_X+rH_{ZXZ}$ has finite range, it cannot cancel this
infinite tail. Thus only points on the curve have finite-range
duals under this fixed KW transformation.

\begin{figure*}[t]
 \centering
 \includegraphics[width=\textwidth]{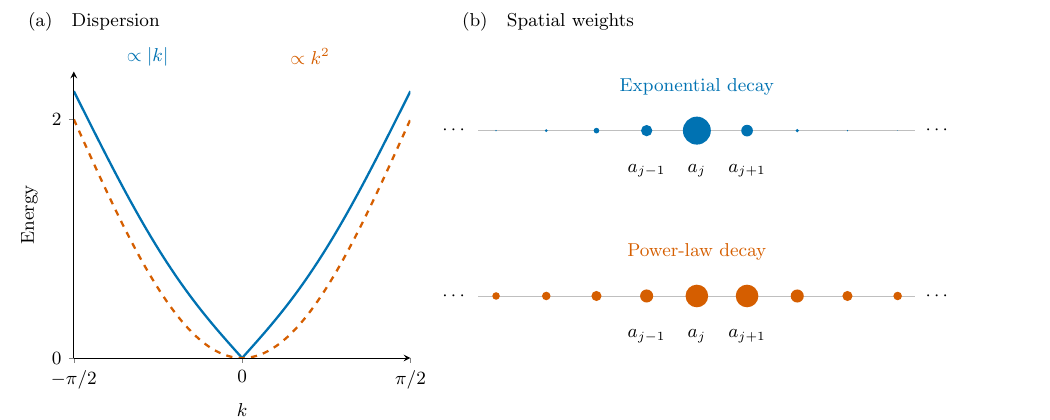}
 \caption{Excitation energies and the action of KW duality on $b_j$ along
 the critical line $\rho=1$. Blue denotes $\lambda=1/4$ and orange $\lambda=1/2$
 in both panels.
 (a) Excitation energies for $|k|\le\pi/2$, linear and
 quadratic near zero momentum, respectively.
 (b) Circle areas are proportional to the magnitudes of the coefficients
 of $a_{j+n}$ in $\KW(b_j)$, using the same scale in both rows.
 The two rows use the same site positions, with $a_j$ at the center.
 Ellipses continue the infinite tails, which decay exponentially
 in the upper row and inversely with distance in the lower row.}
 \label{fig:lifshitzsymmetry}
\end{figure*}

On either open Ising branch, the coefficients of $\KW(b_j)$
decay exponentially [Fig.~\ref{fig:lifshitzsymmetry}(b)] because
the denominator $|1-\lambda_0-\lambda_0 z|$ of $u_{\lambda_0}$
in Eq.~\eqref{eq:lambdaunitphase} stays nonzero on the unit
circle. This symmetry also excludes finite-range
interactions of degree four or higher in the Majoranas
(Table~\ref{tab:hamiltonians}). Indeed, $u_{\lambda_0}$ cannot be rational
because its square, the ratio multiplying $-z h(z^{-1})$
in Eq.~\eqref{eq:clusterdual}, has a simple zero.

\subsection{The Lifshitz point and the Ising ferromagnet}

At the Lifshitz point $(\rho,\lambda)=(1,1/2)$, the coupling matrix in
Eq.~\eqref{eq:isingmatrix} reduces to
\begin{equation}
 \mathsf H(z)=(1-\cos k)
 \begin{pmatrix}0&z\\-z^{-1}&0\end{pmatrix}.
 \label{eq:branchmatrix}
\end{equation}
The excitation energy is $2(1-\cos k)\sim k^2$
(Appendix~\ref{app:quadraticgap}).

As $\lambda_0\to1/2$, the curve in Eq.~\eqref{eq:dualcurve}
approaches $\rho=1$. At the Lifshitz point itself, KW leaves
the Ising bonds $ZZ$ invariant and
relates Hamiltonians throughout the phase diagram
[Fig.~\ref{fig:phase_diagram}(d)].
For $z\ne1$ it is given by
\begin{equation}
 u_{1/2}(z)=\frac{1-z}{|1-z|},\qquad v(z)=0 .
\end{equation}
On the sums of spin operators over all sites, KW acts as
\begin{equation}
 X\longleftrightarrow -ZXZ,\qquad ZZ\longmapsto ZZ .
\end{equation}
Thus the coefficients of $-X$ and $ZXZ$ are interchanged
while the sum of Ising bonds stays fixed,
\begin{equation}
 \begin{aligned}
 H_{\rho,\lambda}&=-\rho(1-\lambda)X-ZZ+\rho\lambda ZXZ\\
 &\longmapsto -\rho\lambda X-ZZ+\rho(1-\lambda)ZXZ\\
 &=H_{\rho,1-\lambda}.
 \end{aligned}
\end{equation}

On a ring of $L>2$ sites the spin flip is
$\eta=\prod_{j=1}^L X_j$. In the even sector ($\eta=1$),
the allowed momenta satisfy $z^L=-1$, avoiding the jump in $u_{1/2}$ at $z=1$. The spin operator $\D$ implementing KW duality
acts as $\sqrt2$ times a unitary in this sector and
annihilates odd states (Sec.~\ref{sec:periodicKW}).
Taking $z^{1/2}=e^{ik/2}$ for $0<k<2\pi$ as in
Sec.~\ref{sec:periodicKW}, we have $u_{1/2}(z)=-iz^{1/2}$.
The Fourier sum in Eq.~\eqref{eq:spincoeff} therefore
reduces to $\widetilde u_r=-L^{-1}\sum_k z^{1-r}$.
In the blocks of $\log K$ in Eq.~\eqref{eq:logblocks},
$\widetilde v_r=0$ and the
only nonzero $\widetilde u_r$ for $|r|<L$ are
$\widetilde u_1=-1$ and $\widetilde u_{1-L}=1$.
The latter accounts for the bond across the seam.
With $T$ the one-site translation to the right, we have
$\D^2=(1+\eta)T^{-1}$.
On the ring the exchange of couplings reads
\begin{equation}
 \D H_{\rho,\lambda}=H_{\rho,1-\lambda}\D .
\end{equation}
Thus a single KW operator is a symmetry along the entire
line $\lambda=1/2$, including the gapped ferromagnet at
$\rho=0$.

At $\rho=0$ the ferromagnet has exactly two ground states,
the two fully $Z$-polarized states. Both are translation
invariant. Each domain wall costs two units of energy,
and walls occur in pairs on a ring, giving a gap of four.

This twofold degeneracy shows that the KW fusion rule alone
does not require the number of ground states to be a multiple
of three. The counting argument in Sec.~\ref{sec:gsconstraints}
relies on exponential localization of the KW transformation.
For the KW transformation shared by the Lifshitz point and
the ferromagnet, the coefficients in the Majorana basis
decay only as $1/|n|$ at displacement $n$.

On the infinite chain, the phase
$u_{1/2}(e^{ik})=-ie^{ik/2}\operatorname{sgn}k$ for
$0<|k|\le\pi$ has Fourier coefficients
\begin{equation}
 (u_{1/2})_n=\frac{1}{\pi(1/2-n)}.
 \label{eq:lifshitzphase}
\end{equation}
Thus in real space,
\begin{equation}
 \begin{aligned}
 \KW(a_j)&=\sum_{n\in\mathbb Z}
 \frac{b_{j-1-n}}{\pi(1/2-n)},\\
 \KW(b_j)&=\sum_{n\in\mathbb Z}
 \frac{a_{j+n}}{\pi(1/2-n)}.
 \end{aligned}
 \label{eq:hilbertrealspace}
\end{equation}
By the Majorana anticommutation relations, the square
summability of the coefficients ensures convergence of
both series in operator norm.
The sequence $(\KW(b_j))_{j\in\mathbb Z}$ is the
Riesz--Titchmarsh discrete Hilbert transform of
$(a_j)_{j\in\mathbb Z}$~\cite{titchmarsh1926,banueloskwasnicki2024}.
Figure~\ref{fig:lifshitzsymmetry} shows how the decay of the Majorana coefficients changes
from exponential to inverse distance as the dispersion
changes from linear to quadratic.

In $\KW(X_0)$ the coefficient of the Pauli string
$i b_{-1-n}a_0$ decays as the inverse distance between its
endpoints. Since $X_0=ia_0b_0$, this coefficient is the product
$[\pi(1/2-n)]^{-1}(2/\pi)$ from the two series in
Eq.~\eqref{eq:hilbertrealspace} at $j=0$. No other pair gives
the same string. An exponentially localized
change of spin basis restoring ordinary KW duality would force
the Fourier coefficients of $u_{1/2}$ to decay
exponentially by Sec.~\ref{sec:KWbasis}, in contradiction
with the inverse-distance decay in Eq.~\eqref{eq:lifshitzphase}.

\begin{samepage}
The Lifshitz Hamiltonian admits no exponentially localized
KW symmetry acting linearly on the Majoranas.
For $k\ne0$, the factor $1-\cos k$ in the Lifshitz coupling
matrix in Eq.~\eqref{eq:branchmatrix} is nonzero, so self-duality requires
\begin{equation}
 \left[\mathsf K(z),\begin{pmatrix}0&z\\-z^{-1}&0\end{pmatrix}\right]=0.
\end{equation}\par
\end{samepage}
Exponential localization would make $\mathsf K$ continuous,
so at $k=0$ it would commute with
$\mathsf J=\left(\begin{smallmatrix}0&1\\-1&0\end{smallmatrix}\right)$.
But at zero momentum the general KW matrix
in Eq.~\eqref{eq:matrixKW} satisfies
\begin{equation}
 \mathsf K(1)=\begin{pmatrix}-v(1)&u(1)\\u(1)&v(1)\end{pmatrix},
 \qquad \mathsf K(1)\mathsf J=-\mathsf J\mathsf K(1).
\end{equation}
Both matrices are invertible, so the two relations are incompatible.

\subsection{Rotating the cluster interaction}

We now rotate the outer spins of each cluster term in the
Lifshitz Hamiltonian. In units where
$H_{\theta=0}=2H_{1,1/2}$, the Hamiltonian is
\begin{equation}
 H_\theta=\sum_j\big[-X_j-2Z_jZ_{j+1}
 +Z_j(\theta)X_{j+1}Z_{j+2}(\theta)\big],
 \label{eq:niuH}
\end{equation}
where $Z_j(\theta)=Z_j\cos(\theta/2)-Y_j\sin(\theta/2)$ and
$0\le\theta<2\pi$. Niu \emph{et al.}~\cite{niu2012} used this rotation to probe the
stability of Majorana end modes under time-reversal breaking.

In the same Majorana
basis as Eq.~\eqref{eq:isingHk}, the coupling matrix is
\begin{equation}
 \mathsf H_\theta(z)=(z-1)
 \begin{pmatrix}
 -B(z)&A(z)\\
 z^{-1}A(z^{-1})&B(z)
 \end{pmatrix},
 \label{eq:rotatedH}
\end{equation}
where $z=e^{ik}$ and
\begin{equation}
 \begin{aligned}
 A(z)&=(1-z)\cos^2\tfrac\theta2\\
 &\quad+(2+z^{-1}+z^{-2})\sin^2\tfrac\theta2,\\
 B(z)&=\tfrac12\sin\theta\,(1+z^{-1})(z+z^{-1}).
 \end{aligned}
\end{equation}
The factor $z-1$ keeps the chain gapless at $k=0$.

As on the Ising branches, normalizing the second column
of the matrix multiplying $z-1$ gives the KW coefficients,
\begin{equation}
 \begin{pmatrix}u(z)\\v(z)\end{pmatrix}
 =\frac{1}{\sqrt{|A(z)|^2+|B(z)|^2}}
 \begin{pmatrix}A(z)\\B(z)\end{pmatrix}.
 \label{eq:niuK}
\end{equation}
The normalization in Eq.~\eqref{eq:niuK} gives $|u|^2+|v|^2=1$.
Since $B(z^{-1})=zB(z)$ and the denominator is invariant
under $z\mapsto z^{-1}$, we also have $v(z^{-1})=zv(z)$.
These are the two KW conditions in Eq.~\eqref{eq:KW_conditions}.
Comparing the entries of $\mathsf K$ in Eq.~\eqref{eq:matrixKW}
with those of $\mathsf H_\theta$ in Eq.~\eqref{eq:rotatedH}
shows that the Hamiltonian is self-dual,
\begin{equation}
 \mathsf H_\theta(z)=(z-1)\sqrt{|A(z)|^2+|B(z)|^2}\,\mathsf K(z).
\end{equation}
At $\theta=0$ we recover the Lifshitz transformation for
$z\ne1$. For every $0<\theta<2\pi$, the KW transformation
is exponentially localized.

By Sec.~\ref{sec:generalinteractions}, a finite-range quartic
Majorana interaction can preserve this symmetry precisely
when $\mathsf K$ is rational. Since $A$ and $B$ are Laurent
polynomials, this requires the square root in
Eq.~\eqref{eq:niuK} to be rational. This occurs at just two angles,
\begin{equation}
 \sin(\theta_*/2)=\frac{\sqrt{2}-1}{2}.
 \label{eq:rotationangle}
\end{equation}
At either angle, the denominator in Eq.~\eqref{eq:niuK}
reduces to the Laurent polynomial
\begin{equation}
 \sqrt{|A(z)|^2+|B(z)|^2}
 =\sqrt{2}\bigl[1-\sin(\theta_*/2)(z+z^{-1})\bigr].
\end{equation}

The special angles do not mark phase transitions
in the quadratic Hamiltonian $H_\theta$. For every
nonzero rotation angle, the dispersion remains linear
near zero momentum. What changes is the set of
interactions compatible with the exact KW symmetry.
At generic nonzero angles, every finite-range
Hamiltonian preserving the corresponding symmetry
is quadratic in Majoranas and gapless. At either
special angle, the KW symmetry of $H_{\theta_*}$ allows finite-range
interactions of arbitrarily high even degree and
admits a gapped self-dual chain with exactly three
ground states on sufficiently large rings.

\section{Interacting chains with a common duality}
\label{sec:numerics}
\label{sec:model}

Interactions can open a gap in the critical transverse-field
Ising chain while preserving KW self-duality. Two lattice
models illustrate how this happens. Rahmani \emph{et al.}~\cite{rahmani2015,rahmani2015phase}
studied an interaction among four consecutive Majoranas.
As the attraction increases, the Ising critical phase ends
at a tricritical Ising point with emergent supersymmetry.
O'Brien and Fendley~\cite{obrienfendley} found the same
transition in a spin chain with a three-spin interaction.
At a frustration-free point in the gapped phase, they
obtained the ground states exactly and showed that two
ordered states coexist with a disordered one.

We deform both models while preserving a common exact KW
symmetry. We ask whether both deformed chains exhibit
order--disorder coexistence and how the deformation shifts
the tricritical point in each model.
To see what the two models have in common, arrange the
transverse fields and Ising bonds in an alternating sequence,
\begin{equation}
 Q_{2j-1}=X_j=ia_jb_j,\quad Q_{2j}=Z_jZ_{j+1}=ib_ja_{j+1}.
 \label{eq:ordinaryQ}
\end{equation}
Pairing operators two or three positions apart in this
sequence gives the two interactions in
\begin{equation}
 \begin{split}
 H(J_2,J_3)={}&-\sum_n Q_n\\
 &+\frac12\sum_n\bigl(J_2\{Q_n,Q_{n+2}\}
                     +J_3\{Q_n,Q_{n+3}\}\bigr).
 \end{split}
 \label{eq:deformedspins}
\end{equation}
In spin variables, the three terms are
\begin{equation}
 \begin{aligned}
 H(J_2,J_3)={}&-\sum_j(X_j+Z_jZ_{j+1})\\
 &+J_2\sum_j(X_jX_{j+1}+Z_jZ_{j+2})\\
 &+J_3\sum_j(X_jZ_{j+1}Z_{j+2}+Z_jZ_{j+1}X_{j+2}).
 \end{aligned}
\end{equation}
The first line is the critical transverse-field Ising chain.
The terms proportional to $J_2$ represent the four-Majorana
interaction in the chain of Rahmani \emph{et al.}, $H(J_2,0)$.
The terms proportional to $J_3$ couple each Ising bond to
the transverse spin on either side, giving the
O'Brien--Fendley model $H(0,J_3)$ when $J_2=0$.

Ordinary KW duality shifts the sequence in
Eq.~\eqref{eq:ordinaryQ} by one position. Since this shift
preserves the separation of each pair, the two interactions
are separately invariant.

To deform both chains while preserving this shift, we keep
Eq.~\eqref{eq:deformedspins} and replace the Majoranas in
Eq.~\eqref{eq:ordinaryQ} by the finite-support variables of
Sec.~\ref{sec:generalinteractions}. For any rational $\mathsf K$,
the reduced fraction in Eq.~\eqref{eq:generatorratio} gives
$a'_j,b'_j$ such that
\begin{equation}
 Q_{2j-1}=ia'_jb'_j,\qquad Q_{2j}=ib'_ja'_{j+1}
 \label{eq:Qprime}
\end{equation}
obey the same shift law under the deformed duality,
\begin{equation}
 \KW(Q_n)=Q_{n-1}.
 \label{eq:Qexchange}
\end{equation}
Thus both deformed chains share the same KW symmetry.
The coefficient vectors of $a'$ and $b'$ are orthogonal at
each momentum (Sec.~\ref{sec:KWbasis}), so $\{a'_j,b'_k\}=0$
for all $j,k$ and each $Q_n$ is Hermitian. The anticommutators
in Eq.~\eqref{eq:deformedspins} keep the interactions Hermitian
even when the deformed operators overlap.

As a simple example, consider a one-parameter deformation
that recovers both original models at $\alpha=0$. We take
\begin{equation}
 u(z)=\frac{1-\alpha z^{-1}}{1-\alpha z},\qquad v(z)=0
 \label{eq:phase}
\end{equation}
with real $\alpha$ satisfying $|\alpha|\ne 1$. For $v=0$, the ratio in
Eq.~\eqref{eq:generatorratio} of Sec.~\ref{sec:generalinteractions}
reduces to
\begin{equation}
 \frac{G(\xi)}{F(\xi)}
 =\frac{\xi^{-1}}{u(\xi^2)}
 =\frac{1-\alpha\xi^2}{\xi-\alpha\xi^{-1}},\qquad \xi^2=z .
\end{equation}
In the expansion $b'(k)+\xi a'(k)=F(\xi)a(k)+G(\xi)b(k)$
of Eqs.~\eqref{eq:generatorcolumns} and~\eqref{eq:sequenceexpansion},
the coefficients of odd and even powers of $\xi$ determine
$a'_j$ and $b'_j$, respectively. Thus
\begin{equation}
 a'_j=a_j-\alpha a_{j-1},\qquad b'_j=b_j-\alpha b_{j+1}.
 \label{eq:xy}
\end{equation}
We denote the resulting Hamiltonian in
Eq.~\eqref{eq:deformedspins} by $H_\alpha(J_2,J_3)$.

In spin variables, using $ib_{j+1}a_j=Y_jY_{j+1}$ and
$ib_{j+1}a_{j-1}=Y_{j-1}X_jY_{j+1}$, we obtain
\begin{align}
 Q_{2j-1}={}&X_j+\alpha(Y_{j-1}Y_j+Y_jY_{j+1})
 \nonumber\\
 &-\alpha^2Y_{j-1}X_jY_{j+1},\label{eq:spinodd}\\
 Q_{2j}={}&Z_jZ_{j+1}+\alpha(X_j+X_{j+1})
 +\alpha^2Y_jY_{j+1}.\label{eq:spineven}
\end{align}

\begin{figure*}[!t]
 \centering
 \includegraphics[width=0.88\textwidth]{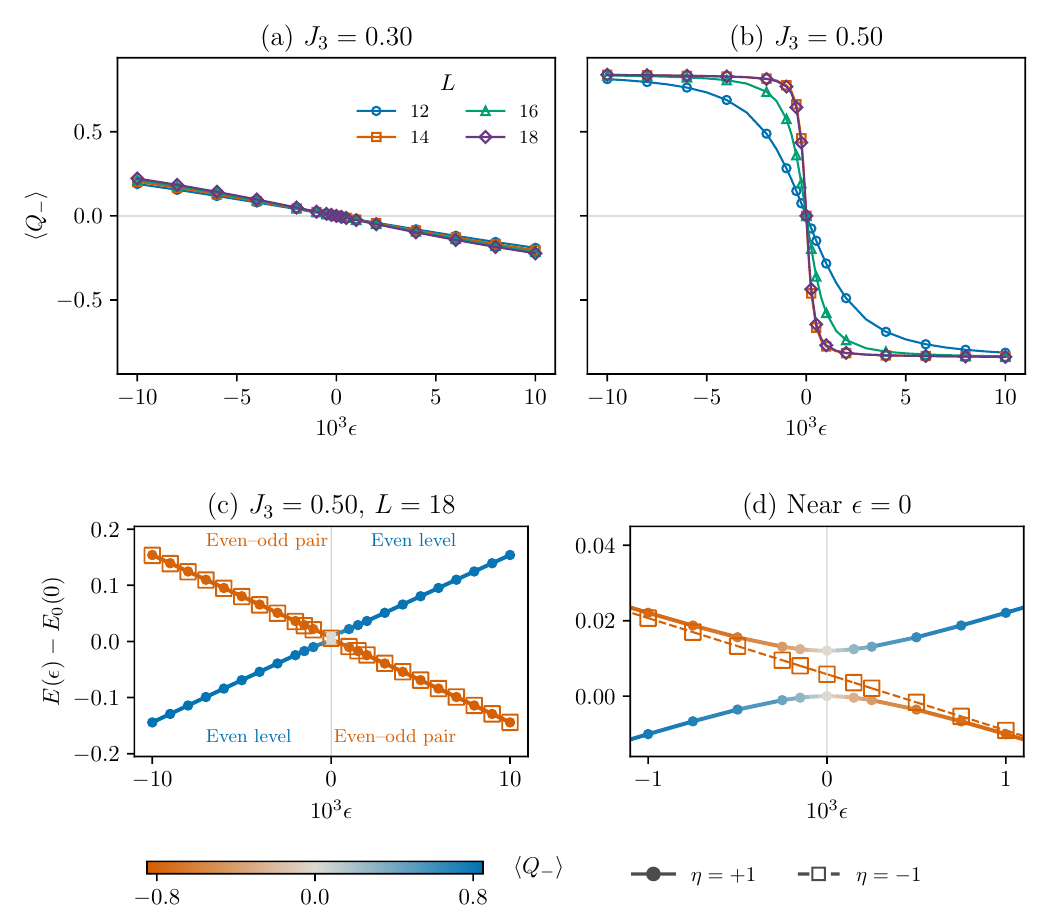}
 \caption{Response of the deformed O'Brien--Fendley model at $\alpha=0.2$
 to a duality-breaking field $\epsilon LQ_-$.
 (a,b) Ground-state expectation of $Q_-=L^{-1}\sum_j(Q_{2j-1}-Q_{2j})$
 for two values of $J_3$. The interaction is stronger in (b).
 (c) At the stronger coupling, the two lowest levels even under spin flip
 (circles) and the lowest odd level (squares) relative to the zero-field
 ground-state energy. Color gives $\langle Q_-\rangle$ in each eigenstate.
 (d) Enlargement of the avoided crossing between the even levels.}
 \label{fig:ffresponse}
\end{figure*}

\begin{figure*}[!t]
 \centering
 \includegraphics[width=0.96\textwidth]{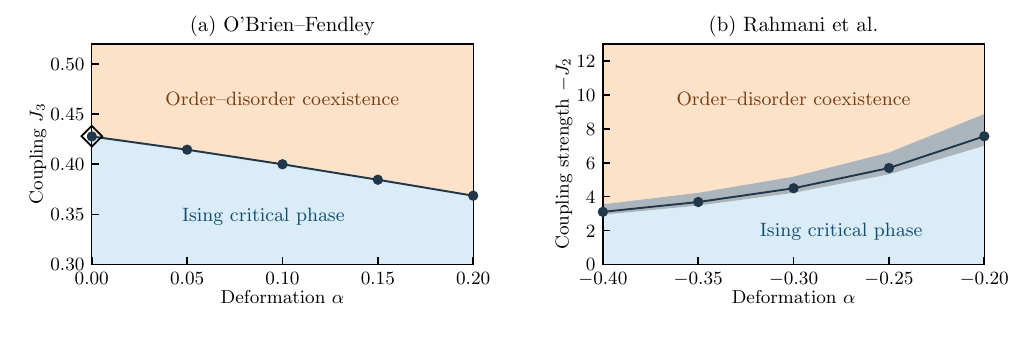}
\caption{Estimated phase diagrams of the two self-dual chains
 obtained from the Hamiltonian in Eq.~\eqref{eq:deformedspins} with the spin operators $Q_n$ in
 Eqs.~\eqref{eq:spinodd} and~\eqref{eq:spineven}.
 (a) Deformed O'Brien--Fendley model ($J_2=0$).
 (b) Deformed spin representation of the interacting Majorana chain
 of Rahmani \emph{et al.}\ ($J_3=0$, $J_2<0$).
 Blue denotes the Ising critical phase and orange denotes
 order--disorder coexistence.
 Circles mark the estimated tricritical couplings and gray bands
 span the range of finite-size extrapolations (Appendix~\ref{app:boundary}).
 Lines guide the eye and nearly hide the band in (a).
 The open diamond marks the estimate for the undeformed
 O'Brien--Fendley model in Ref.~\cite{obrienfendley}.}
 \label{fig:interactingphasediagrams}
\end{figure*}

On rings of $L\ge4$ sites the KW operator $\D$ implements
the shift $\D Q_n=Q_{n-1}\D$ (Sec.~\ref{sec:periodicKW}).
Thus $[\D,H_\alpha(J_2,J_3)]=0$. The operator $\D$ acts as
$\sqrt{2}$ times a unitary on states even under the spin flip
$\prod_j X_j$ and annihilates odd states.

\begin{samepage}
To write $\D$ explicitly in spin variables, we substitute
Eq.~\eqref{eq:phase} into Eq.~\eqref{eq:spincoeff}.
On the grid $z^L=-1$ with $z^{1/2}=e^{ik/2}$ and
$0<k<2\pi$, this gives
\begin{equation}
 \widetilde v_r=0,\qquad
 \widetilde u_r=-\frac{i}{L}\sum_k z^{1/2-r}
 \frac{1-\alpha z^{-1}}{1-\alpha z} .
 \label{eq:interactingD}
\end{equation}
Using Eq.~\eqref{eq:interactingD} to evaluate the blocks of
$\log K$ in Sec.~\ref{sec:periodicKW} gives the explicit
spin representation of $\D$ in Eq.~\eqref{eq:spinD}.
The resulting operator $\D$ is the same for both chains
and is independent of $J_2$ and $J_3$.\par
\end{samepage}

Both models remain exactly self-dual even though the
transverse field and Ising coupling are unequal for
$\alpha\ne0$. The coefficients of $X_j$ and $Z_jZ_{j+1}$
are $-(1+2\alpha)$ and $-1$, respectively, independent
of $J_2$ and $J_3$.

\subsection{Numerical evidence for order--disorder coexistence}
\label{sec:coexistence}

At strong coupling, we test whether the subspace spanned
by the three lowest energy eigenstates of each deformed
chain contains two ordered states and one disordered state.

On a ring, the longitudinal magnetization
$M=L^{-1}\sum_j Z_j$ has zero expectation in any state of
definite spin-flip parity. We therefore diagonalize $M$
within the subspace spanned by the three lowest energy
eigenstates (two even and one odd). Spin flip reverses $M$,
so the nonzero eigenvalues of the projected magnetization
come in opposite pairs. In both models the correlation
$|\langle Z_j Z_{j+L/2}\rangle|$ across half the ring is large
in the two oppositely magnetized states and small in the
state with zero magnetization (Appendix~\ref{app:response}).

Spin flip exchanges the magnetized states. Their symmetric
and antisymmetric combinations account for one even and
one odd state, leaving the nonmagnetic state even.
The nonmagnetic state and the symmetric combination of
the magnetized pair span the same subspace as the two
lowest even energy eigenstates at zero field.

In the deformed O'Brien--Fendley model, we also measure
the difference per site between the sums of $Q_n$ over
odd and even indices,
\begin{equation}
 Q_-=\frac1L\sum_j(Q_{2j-1}-Q_{2j}).
 \label{eq:orderobservables}
\end{equation}
At $\alpha=0$, $Q_-=L^{-1}\sum_j(X_j-Z_jZ_{j+1})$ measures the
difference between transverse magnetization and nearest-neighbor Ising correlation.
For the deformed chain at strong coupling, we evaluate
$\langle Q_-\rangle$ in the three eigenstates of the
projected magnetization at zero field. It is negative
in both magnetized states and positive in the nonmagnetic
state (Appendix~\ref{app:response}).

We now add a duality-breaking field $\epsilon LQ_-$
and compare the spectra for opposite signs of $\epsilon$.
For any
$\alpha$, the shift $Q_n\mapsto Q_{n-1}$ exchanges the sums
over odd and even indices. Thus $\D Q_-=-Q_-\D$, and
\begin{equation}
 \begin{aligned}
 &\D[H_\alpha(0,J_3)+\epsilon LQ_-]\\
 &\qquad=[H_\alpha(0,J_3)-\epsilon LQ_-]\D.
 \end{aligned}
\end{equation}
In the sector even under spin flip, $\D/\sqrt{2}$ is unitary,
so reversing the field leaves the spectrum unchanged.
At zero field, $\D/\sqrt{2}$ commutes with the Hamiltonian
and hence preserves each nondegenerate even energy eigenstate
up to a phase. Since it reverses the sign of $Q_-$,
$\langle Q_-\rangle=0$ in each of these eigenstates.
In the odd sector, $\D$ vanishes, so the spectrum need
not be invariant under field reversal.

Figure~\ref{fig:ffresponse} shows the response of the energy
eigenstates of the perturbed Hamiltonian at each value of
$\epsilon$. The ground-state expectation
$\langle Q_-\rangle$ varies nearly linearly with $\epsilon$ at
weaker coupling but changes steeply near zero field at stronger
coupling [panels (a,b)].
At the stronger coupling, the two even levels undergo an avoided crossing
near zero field. Away from the crossing, the nearly
degenerate even and odd levels lie below the other even level
for positive fields and above it for negative fields [panel (c)].
In both even eigenstates, $\langle Q_-\rangle$
changes sign as the field passes through zero [panel (d)].

\subsection{Tricritical boundary}

Figure~\ref{fig:interactingphasediagrams} compares the estimated
boundaries between Ising criticality and order--disorder
coexistence. In the ranges shown, increasing $\alpha$ lowers
the tricritical $J_3$ in the O'Brien--Fendley model but raises
the tricritical $-J_2$ in the interacting Majorana chain. In both models the central charge near the boundary is
consistent with tricritical Ising theory.

The boundary is harder to locate in the interacting Majorana
chain, where two estimates based on different gap ratios disagree more as the
deformation weakens (Appendix~\ref{app:boundary}).

\section{Discussion and conclusions}
\label{sec:discussion}

We have developed a general framework for deforming lattice
KW duality while preserving its algebraic structure.
For each exponentially localized deformation acting linearly
on Majorana operators, we classified and constructed all
pairs of finite-range Hamiltonians exchanged by the duality
in translation- and spin-flip-invariant spin-$1/2$ chains.
We also determined which deformed KW symmetries admit
finite-range interactions beyond quadratic order in the
Majoranas. For every such symmetry, we constructed a
gapped self-dual spin chain.

Our results broaden the class of lattice models
in which exact KW symmetries can be identified.
Such a symmetry need not exchange transverse fields
and Ising bonds.
In the transverse-field Ising chain with a cluster
interaction, we found an exact lattice KW symmetry at every
point along both Ising critical branches by allowing the
duality transformation itself to vary along each branch.
Each transformation also relates distinct Hamiltonians away
from criticality. We further constructed deformations of the
interacting chains of Rahmani \emph{et al.}\ and O'Brien and
Fendley that share an exact KW symmetry even when the
transverse field and Ising coupling are unequal.

All the exponentially localized dualities in our construction
are unitarily equivalent to ordinary KW duality. Yet the
change of basis can give a local operator an infinite tail.
Whether these tails cancel in the Hamiltonian determines
which interactions are possible at strictly finite range.
If any entry of $\mathsf K(z)$ is nonrational, every
finite-range self-dual chain is quadratic in Majoranas
and gapless. If all entries are rational,
we can construct finite-range self-dual interactions of
any even degree greater than two in the Majorana operators.

The Lifshitz point where the two Ising branches meet
illustrates how much the physical consequences of KW
symmetry depend on locality. For the exponentially localized
symmetries studied here, the number of asymptotically
degenerate ground states of a gapped finite-range self-dual
chain with unbroken translation symmetry is a multiple of
three. At the Lifshitz point, the coefficients of the KW
transformation on Majorana operators decay only as the
inverse distance. Remarkably, the same KW operator that
commutes with the Lifshitz Hamiltonian also commutes with
the Hamiltonian of the gapped Ising ferromagnet. It obeys
the usual KW fusion rule, yet the ferromagnet has just two
ground states, both translation invariant.

Throughout this work, we have restricted ourselves to KW
transformations that act linearly on Majorana operators.
Relaxing this restriction may reveal exact KW symmetries
in an even broader class of interacting spin chains.

More generally, our results suggest that exact non-invertible
symmetries may be more widespread in lattice models than
previously recognized. Understanding how their physical
consequences depend on locality remains an important open
problem. A natural next step is to explore whether other
non-invertible symmetries can likewise be deformed to
accommodate a broader class of microscopic Hamiltonians.

\begin{acknowledgments}
R.M. acknowledges support from the Research Grants Council of
Hong Kong through the Hong Kong PhD Fellowship Scheme
(No.~PF25-14892).
\end{acknowledgments}

\section*{AI Use Disclosure}

We used OpenAI Codex (GPT-6 series) to help develop the proofs,
write numerical and plotting code, check references, and draft
and revise the manuscript. We directed separate checks of the
derivations and numerical results.
\appendix

\section{Finite-range interactions of degree four and above}

\label{app:rationality}

\subsection{Why interactions of degree four and above require rational \texorpdfstring{$\mathsf K$}{K}}
\label{app:necessity}

Section~\ref{sec:generalinteractions} constructs interactions
from a finite combination of Majoranas and its finite-support
KW image. We reverse this argument. From any finite-range
dual pair with a nonzero interaction of degree four or
higher, we extract one such combination. Its coefficients
and those of its image then determine $\mathsf K$.

\textit{Extracting a finite combination and its dual.}
Finite range bounds the separation of two Majoranas in a
quadratic term but leaves the pair free to move along the
chain. In a higher-degree term, fixing a third Majorana
confines the first two to a finite interval.

Consider a finite-range dual pair $H,H^{\rm dual}$.
Suppose that $H$ has a nonzero term of even degree $N\ge4$
after summing over translations. Write this part of $H$ as
\begin{equation}
 H_N=i^{N/2}\sum_{n_1,\ldots,n_N}
 C_{n_1\ldots n_N}\chi_{n_1}\cdots\chi_{n_N},
\end{equation}
where $\chi_{2j-1}=a_j$ and $\chi_{2j}=b_j$.
We take the coefficients real and fully antisymmetric.
They are unchanged when all indices increase by two and
vanish when any two indices are farther apart than the
interaction range of $H$, measured here in Majorana indices.

Write the KW transformation in real space as
\begin{equation}
 \KW(\chi_j)=\sum_i K_{ij}\chi_i .
\end{equation}
For distinct $j$ the operators $\KW(\chi_j)$ anticommute,
so their product equals its antisymmetrization. Expanding
the antisymmetrized product cancels all terms with repeated
Majoranas. Thus KW preserves the degree, and the coefficients
of degree $N$ in $H^{\rm dual}$ are
\begin{equation}
 C^{\rm dual}_{m_1\ldots m_N}
 =\sum_{n_1,\ldots,n_N}
 C_{n_1\ldots n_N}\prod_{j=1}^N K_{m_j n_j}.
 \label{eq:dualcoefficients}
\end{equation}

Fix $n_3,\ldots,n_N$ and collect the remaining coefficients
in a matrix $C$,
\begin{equation}
 C_{rs}=C_{rs n_3\ldots n_N}.
\end{equation}
For $C_{rs}$ to be nonzero, neither $|r-n_3|$ nor
$|s-n_3|$ can exceed the interaction range of $H$.
Thus $C$ has only finitely many nonzero entries.

We want to show that each column of $C$ still has finite
support after applying $K$. To use the finite range of
$H^{\rm dual}$, first transform both free indices, giving
$KCK^{\mathsf T}$. Equivalently, undo the last $N-2$
transformations in Eq.~\eqref{eq:dualcoefficients} using
$K^{-1}=K^{\mathsf T}$. We can reorder the sums because
the coefficients of $H_N$ are bounded and exponential
decay uniformly bounds the absolute row and column sums
of $K$. Thus
\begin{equation}
 (KCK^{\mathsf T})_{rs}
 =\sum_{m_3,\ldots,m_N} C^{\rm dual}_{rs m_3\ldots m_N}
 \prod_{j=3}^{N}K_{m_j n_j}.
 \label{eq:twokw}
\end{equation}
The right-hand side vanishes whenever $|r-s|$ exceeds
the range of $H^{\rm dual}$. Thus each column of
$KCK^{\mathsf T}$ has finite support.

Since $C$ has finite rank, so does $KCK^{\mathsf T}$.
Finitely many columns therefore span all the others.
Outside the union of their supports every row vanishes.
These rows remain zero when we undo the transformation
on the second index,
\begin{equation}
 (KCK^{\mathsf T})K=KC .
\end{equation}
Thus each column of $C$ and the corresponding column
of $KC$ both have finite support.

Since $H_N\ne0$, we can choose the fixed indices so that
some column $s$ of $C$ is nonzero. This gives the desired
finite combination and its dual,
\begin{equation}
 c_0=\sum_r C_{rs}\chi_r,\qquad
 \KW(c_0)=\sum_r(KC)_{rs}\chi_r .
\end{equation}

\textit{Recovering the KW matrix.}
Let $c_j$ be the translates of $c_0$ and write their
Fourier transform as
$c(k)=(a(k),b(k))w(z)$. The coefficients of $\KW(c_0)$
form the vector $\mathsf K(z)w(z)$. Both vectors have
Laurent-polynomial entries. Since $\KW^2(c_j)=c_{j-1}$,
the pair obeys the ordinary KW rule,
\begin{equation}
 \mathsf M(z)=\bigl(\mathsf K(z)w(z),\,w(z)\bigr),\qquad
 \mathsf K\mathsf M=\mathsf M\mathsf K_0 .
 \label{eq:finitepairmatrix}
\end{equation}

These columns are independent over $\mathbb R(z)$.
Otherwise $\mathsf K w=f(z)w$ for some rational function
$f$. Applying KW twice gives $f(z)^2=z^{-1}$, which is
impossible since a rational square cannot have a simple
pole at zero. Hence
\begin{equation}
 \mathsf K=\mathsf M\mathsf K_0\mathsf M^{-1}
\end{equation}
has rational entries. Any apparent poles in the annulus
of analyticity of $\mathsf K$ are removable.

\subsection{Expanding finite combinations in the primed variables}
\label{app:generators}

Let $c_j$ be the translates of any finite linear combination
$c_0$ whose dual also has finite support. Interleaving them
with their KW images gives a sequence
\begin{equation}
 \chi^{(c)}_{2j}=c_j,\qquad \chi^{(c)}_{2j-1}=\KW(c_j)
\end{equation}
that shifts by one index under KW. By
Sec.~\ref{sec:generalinteractions}, it is a finite linear
combination of shifts of the sequence $\chi'_n$ obtained
from the reduced fraction $G/F$. Taking $n=0$ gives
\begin{equation}
 c_0=\sum_r h_r\chi'_r .
\end{equation}

\subsection{Why products of the primed variables suffice}
\label{app:complete}

Let $H_N$ be the part of highest Majorana degree $N\ge4$
in $H$. Each primed variable has finite support, but expressing
a single original Majorana in the primed variables can require
an infinite sum. We show that in the expansion of $H_N$,
terms with widely separated primed indices cancel because
both $H$ and its dual have finite range.

For the primed variables obtained from the reduced fraction in
Appendix~\ref{app:generators}, let $P$ and $\mathsf P(z)$
denote the real-space and momentum-space coefficient matrices, respectively,
\begin{align}
 \chi'_s&=\sum_r P_{rs}\chi_r ,\\
 (a'(k),b'(k))&=(a(k),b(k))\mathsf P(z).
\end{align}
Here $\chi'_{2j-1}=a'_j$, $\chi'_{2j}=b'_j$, and
$\mathsf P(z)$ is the Fourier transform of $P$ with
$z=e^{ik}$.

To express the original Majoranas in the primed variables
we need $P^{-1}$.
Comparing the coefficients of $a(k),b(k)$ in
$b'(k)\pm\xi a'(k)$ at the same $z=\xi^2$ gives
\begin{equation}
 \mathsf P(z)\begin{pmatrix}\pm\xi\\1\end{pmatrix}
 =\begin{pmatrix}F(\pm\xi)\\G(\pm\xi)\end{pmatrix}.
 \label{eq:paircolumns}
\end{equation}
Neither column on the right vanishes since $F,G$ are coprime. By
the eigenvalue equation~\eqref{eq:seqeigen}, they are eigenvectors of the
unitary matrix $\mathsf K(z)$ with distinct eigenvalues
$\pm\xi^{-1}$, so they are orthogonal.
Thus $\mathsf P$ is invertible at every momentum.
Since $\mathsf P$ has Laurent-polynomial entries and its
determinant has no zeros on the unit circle, $\mathsf P^{-1}$
is analytic on an annulus about the circle. Its Fourier
coefficients, the entries of $P^{-1}$, decay exponentially
with separation. Thus the columns of $P^{-1}$ give the
coefficients of the original Majoranas in the primed
variables.

To bound the separation of two primed indices, we first
expand just those two factors. Fix $n_3,\ldots,n_N$ and write
$C_{rs}=C_{rs n_3\ldots n_N}$ as in Appendix~\ref{app:necessity}.
Each column of $C$ and the corresponding column of $KC$ have finite support.
Thus Appendix~\ref{app:generators} gives a finite expansion of
each column in the primed variables.

Denote the coefficient matrix
after expanding these two factors in the primed variables by $C'$. Substituting
$\chi'_s=\sum_r P_{rs}\chi_r$ in both factors gives
\begin{equation}
 C=PC'P^{\mathsf T}.
\end{equation}
Hence
\begin{equation}
 C'=(P^{-1}C)(P^{-1})^{\mathsf T}.
\end{equation}
Only finitely many columns of $C$ are nonzero. Their
expansions in the primed variables are the corresponding
columns of $P^{-1}C$, each with finite support. Outside the
union of these finitely many supports, every row of $P^{-1}C$
vanishes. Right multiplication by $(P^{-1})^{\mathsf T}$
preserves these zero rows.

The same change of basis acts on both indices, so
$C^{\mathsf T}=-C$ implies $(C')^{\mathsf T}=-C'$.
Every zero row of $C'$ therefore gives a zero column
at the same index. Hence $C'$ has finite support.

For each fixed $n_3,\ldots,n_N$ we have thus bounded the
separation of the two primed indices. To make the bound
uniform, translate all indices by an even integer so that
$n_3$ becomes $1$ or $2$ according to its parity.
For $C$ to be nonzero, the distance of each remaining
fixed index from $n_3$ cannot exceed the range of $H$.
Take the largest bound over these finitely many choices.
Translating back shifts both primed indices by the same
amount, since $P$ and $P^{-1}$ commute with translation
by one spin site.

To expand all $N$ factors, replace $K$ by $P^{-1}$ in
the sum in Eq.~\eqref{eq:dualcoefficients}. The entries of
$P^{-1}$ also decay exponentially, so the same bound on
the sum of absolute values applies with $P^{-1}$ in place
of $K$. We can thus start with any two factors.
Expanding the remaining factors keeps the two primed
indices fixed. If their separation exceeds the bound just
proved, every term in this remaining sum is zero. This
proves finite range for the expansion of $H_N$. Its
coefficients are real and fully antisymmetric because
the same real matrix $P^{-1}$ acts on every index.

At degree $N=2m$ we can put the primed variables in increasing
order of their indices. For adjacent factors we use
\begin{equation}
 \chi'_r\chi'_s=-\chi'_s\chi'_r+\{\chi'_r,\chi'_s\}.
\end{equation}
The anticommutator is a scalar, so only the first term
contributes at degree $N$. Its minus sign
cancels the sign from the antisymmetric coefficients. Thus
all $N!$ permutations of distinct indices contribute equally
to the ordered product, and repeated indices have zero
coefficient.

Translation by one spin site adds two to every index.
Thus two ordered products are translates precisely when
their offsets from the first index and the parity of that
index agree. The translation sums for different choices of offsets
and starting parity have no ordered products in common.

In Sec.~\ref{sec:generalinteractions} we added the two translation
sums for $N$ consecutive primed variables with equal couplings.
To see why their degree-$N$ terms cannot cancel, we prove
linear independence at degree $N$ for all choices of offsets
and starting parity. Take a linear combination of the sums
and write its
coefficients in fully antisymmetric form. For each
ordered product, divide its coefficient by $N!$ and
assign this weight to each permutation of its indices
with the sign of the permutation. By the sign cancellation
above, this preserves the degree-$N$ part.

Substituting $\chi'_s=\sum_r P_{rs}\chi_r$ applies $P$
to every index of this antisymmetric array. If the
degree-$N$ part vanishes in the original Majoranas,
the transformed array is zero. Applying $P^{-1}$ to
each index then gives zero for every weight we assigned.
Since each ordered product occurs in just one translation
sum, the coefficient of every sum must vanish.

Taking the Hermitian part of each product with phase $i^m$
preserves its degree-$N$ part. The adjoint conjugates the
phase and reverses the order of the factors. Restoring their
order takes $N(N-1)/2$ interchanges, so at degree $N=2m$
the two signs cancel,
\begin{equation}
 (-i)^m(-1)^{N(N-1)/2}=(-i)^m(-1)^m=i^m .
\end{equation}

Group the ordered products in $H_N$ by their offsets and
the parity of their first index. Within each group the
products have the same coefficient by translation
invariance. After factoring out $i^m$, use these real
coefficients as $J_{\mathrm{odd}}$ and $J_{\mathrm{even}}$
in Eq.~\eqref{eq:allinteractions}. The degree-$N$ part of
the resulting interaction is $H_N$.

Subtract this interaction, including its lower-degree
terms and constants, from $H$. Subtract its KW transform
from $H^{\rm dual}$. Both interactions have finite range
because the primed variables have finite support and KW
shifts each of their indices by one.
Since KW preserves Majorana degree, this removes the
degree-$N$ part of both Hamiltonians. At each lower
even degree down to four, choose the couplings again to
match that degree and subtract the interaction and its
KW transform. This leaves a quadratic dual pair and a
common additive constant.

\section{Quadratic Hamiltonians}
\subsection{Classification of dual pairs}
\label{app:quadraticpairs}

The classification depends on the linear relations among
the entries of
\begin{equation}
 \mathsf K(z)=\begin{pmatrix}
 -v(z)&u(z)\\ z^{-1}u(z^{-1})&v(z)
 \end{pmatrix}.
\end{equation}
Recall that $d_{\mathsf K}$ is the dimension of their span
over the field $\mathbb R(z)$ of real rational functions.
Since $z^{-1}$ belongs to this field, it suffices to consider
$u(z),u(z^{-1})$ and $v(z)$.

Over $\mathbb R(z)$ we seek a nonscalar matrix $\mathsf H_+$
commuting with $\mathsf K$ and a nonzero matrix $\mathsf H_-$
anticommuting with $\mathsf K$.
We then show that the same existence criteria hold for
finite-range couplings with the required antisymmetry.

\textit{Self-dual Hamiltonians.}
At each $z$ on the unit circle, a matrix commuting with $\mathsf K$ has the form
\begin{equation}
 \mathsf H_+=f\mathsf I+g\mathsf K .
\end{equation}
Indeed, $\mathsf K$ has distinct eigenvalues $\pm\xi^{-1}$
with $\xi^2=z$. In its eigenbasis every commuting matrix
is diagonal, and $\mathsf I$ and $\mathsf K$ span the
diagonal matrices.

Since $\mathsf K$ is traceless, subtracting the scalar part
leaves
\begin{equation}
 \mathsf H_+-\tfrac12\operatorname{tr}(\mathsf H_+)\mathsf I
 =g\mathsf K .
\end{equation}
For a nonscalar $\mathsf H_+$ with rational entries, the
left side is nonzero and rational. The factor $g$ cancels
in ratios of nonzero entries of $\mathsf K$, so all these
ratios are rational. Thus any one nonzero entry spans
all the others over $\mathbb R(z)$, giving $d_{\mathsf K}=1$.

Conversely, when $d_{\mathsf K}=1$, dividing $\mathsf K$ by
any nonzero entry gives a rational, traceless, nonzero matrix
commuting with $\mathsf K$.

\textit{Distinct dual Hamiltonians.}
Since conjugation by $\mathsf K$ preserves the trace,
\begin{equation}
 \operatorname{tr}\mathsf H_-
 =\operatorname{tr}(\mathsf K\mathsf H_-\mathsf K^{-1})
 =-\operatorname{tr}\mathsf H_- .
\end{equation}
For a traceless $\mathsf H_-$, the anticommutator
is a scalar matrix. In the original basis,
\begin{align}
 \mathsf H_-&=\begin{pmatrix}x&y\\w&-x\end{pmatrix},\\
 \{\mathsf K,\mathsf H_-\}
 &=[w u(z)+z^{-1}y u(z^{-1})-2xv(z)]\mathsf I .
\end{align}
As $x,y,w$ range over $\mathbb R(z)$, the coefficients
$w,z^{-1}y,-2x$ can be chosen independently. Thus there exists a nonzero
$\mathsf H_-$ anticommuting with $\mathsf K$ exactly when
$u(z),u(z^{-1}),v(z)$ are linearly dependent over
$\mathbb R(z)$, or equivalently $d_{\mathsf K}\le2$.

\textit{Finite-range couplings.}
Multiply either nonzero traceless solution by the product
of its denominators to obtain a Laurent-polynomial matrix
$\mathsf H$. Write $\mathsf K\mathsf H=\pm\mathsf H\mathsf K$,
with $+$ for the self-dual part and $-$ for the part that
changes sign. Transposing at $z^{-1}$ and using
$\mathsf K(z^{-1})^{\mathsf T}=z\mathsf K(z)$ gives
\begin{equation}
 \mathsf H(z^{-1})^{\mathsf T}\mathsf K(z)
 =\pm\mathsf K(z)\mathsf H(z^{-1})^{\mathsf T}.
\end{equation}
Thus both terms in the difference
$\mathsf H(z)-\mathsf H(z^{-1})^{\mathsf T}$ obey the same
sign condition. This difference is antisymmetric under
the combination of transposition and $z\mapsto z^{-1}$. If it vanishes,
$\mathsf H$ is symmetric under this operation, so multiplying
by $z-z^{-1}$ gives a nonzero antisymmetric solution.

\subsection{Why self-dual quadratic chains are gapless}
\label{app:quadraticgap}

Section~\ref{sec:gsconstraints} shows that self-duality forces
$\mathsf H(1)=0$. We show how the zero at $k=0$ produces
low-energy spin excitations even though a single Majorana
changes spin-flip parity.

Each pair of distinct momenta $(k,-k)$ gives two modes whose occupations
we can reverse together. Fix the parity $p$ of a ground
state, so $e^{ikL}=-p$. For $0<k<\pi$, collect the two
fermion annihilation operators in a column,
\begin{equation}
 c_k=\frac{1}{\sqrt{2L}}\begin{pmatrix}a(-k)\\b(-k)\end{pmatrix}.
\end{equation}
On a ring the integral in Eq.~\eqref{eq:momentumquadratic}
becomes $L^{-1}\sum_k$. Since
$\mathsf H(e^{-ik})^{\mathsf T}=-\mathsf H(e^{ik})$,
reordering the fermions makes the terms at $k$ and $-k$
equal up to a constant. Together they give
\begin{equation}
 H_{k,-k}=c_k^\dagger\bigl[2i\mathsf H(e^{ik})\bigr]c_k
 +\mathrm{const}.
\end{equation}
Changing one occupation in the diagonal basis changes the
energy by an eigenvalue of $2i\mathsf H(e^{ik})$ up to sign,
hence by at most
$2\|\mathsf H(e^{ik})\|$.

Choose a ground state with definite occupations. For each
of the first $n$ positive momenta, reverse both occupations
in that pair alone. The resulting $n$ states are mutually
orthogonal and have the original parity. For fixed $n$,
each such $k$ is $O(L^{-1})$, so the energy cost is at most
$4\|\mathsf H(e^{ik})\|=O(L^{-1})$. Since $n$ is arbitrary,
no ground-state multiplet of fixed size can remain separated
by a nonzero gap as $L\to\infty$.

\section{Unitary equivalence to ordinary KW duality}
\label{app:basis}
\subsection{Constructing the unitary change of basis}
\label{app:comparison}

We seek a matrix $\mathsf U$ that is unitary on the circle,
has a Laurent series with real coefficients and satisfies
$\mathsf K\mathsf U=\pm\mathsf U\mathsf K_0$, where
$\mathsf K_0$ implements the ordinary KW shift.
The sign cancels in products of an even number of Majoranas.

\textit{Polar decomposition.}
We again pair a linear combination of Majoranas with its
KW image. For an exponentially localized basis, the image
may have an infinite tail. What matters now is that the
two vectors be independent at \emph{every} momentum.
Invertibility over $\mathbb R(z)$ in
Appendix~\ref{app:necessity} alone would allow isolated
zeros of the determinant on the unit circle.

For any analytic $\mathsf K$, take $w_a a_j+w_b b_j$ at
each site, with a fixed real unit vector
$w=(w_a,w_b)^{\mathsf T}$. As in Eq.~\eqref{eq:finitepairmatrix},
the pair obeys the ordinary KW rule,
\begin{equation}
 \mathsf M(z)=\bigl(\mathsf K(z)w,\,w\bigr),\qquad
 \mathsf K\mathsf M=\mathsf M\mathsf K_0 .
\end{equation}

The columns become dependent only if $w$ is an eigenvector
of $\mathsf K(z)$. Suppose $w$ is an eigenvector at some $z$, and
let $w_\perp$ be a real unit vector orthogonal to $w$.
Since $\mathsf K(z)$ preserves inner products,
$\mathsf K(z)w_\perp$ is orthogonal to $\mathsf K(z)w$ and
hence to $w$. The orthogonal complement of $w$ is
one-dimensional, so $w_\perp$ is also an eigenvector.
Thus $\mathsf K(z)$ is diagonal in a real orthonormal
basis and is therefore symmetric.

Since $\mathsf K_{ab}(-1)=-\mathsf K_{ba}(-1)=\pm1$,
analyticity implies that $\mathsf K(z)$ is symmetric at
only finitely many points on the unit circle.
At each such point
$\mathsf K(z)$ has two distinct eigenvalues. Choosing $w$
outside this finite set of eigendirections ensures that
$\mathsf M$ is invertible on the entire unit circle.

To orthonormalize the columns, take the unitary factor
in the polar decomposition. Since $\mathsf M$ has real
Laurent coefficients, on the unit circle we have
\begin{equation}
 \mathsf U_0(z)=\mathsf M(z)
 \bigl[\mathsf M(z^{-1})^{\mathsf T}\mathsf M(z)\bigr]^{-1/2}.
 \label{eq:polarKW}
\end{equation}
Applying $\mathsf K$ to both columns preserves their inner
products. Since $\mathsf K\mathsf M=\mathsf M\mathsf K_0$,
the Gram matrix $\mathsf M(z^{-1})^{\mathsf T}\mathsf M(z)$
is invariant under conjugation by $\mathsf K_0$.
Hence its inverse square root commutes with $\mathsf K_0$,
giving $\mathsf K\mathsf U_0=\mathsf U_0\mathsf K_0$.
Positive definiteness on the circle ensures that the
inverse square root extends analytically to a smaller
annulus and respects complex conjugation. Thus $\mathsf U_0$
has real, exponentially decaying Laurent coefficients.

\textit{Preserving finite range for rational $\mathsf K$.}
In a finite-range dual pair, products of $a'_j,b'_j$ and
their translates generate all interactions of degree four
and above (Sec.~\ref{sec:generalinteractions}). We therefore
choose this pair and adjust the phase of $\mathsf U_0$ to
keep both variables finitely supported in the new basis.
Their coefficient matrix $\mathsf P$ comes from the reduced
fraction $G/F$ in Eq.~\eqref{eq:generatorratio},
\begin{equation}
 (a'(k),b'(k))=(a(k),b(k))\mathsf P(z),\qquad z=e^{ik}.
 \label{eq:primedFourierP}
\end{equation}
Here the second column represents $b'_j$ and the first
represents its KW image. Thus Eq.~\eqref{eq:halftranslation} gives
\begin{equation}
 \mathsf K\mathsf P=\mathsf P\mathsf K_0 .
\end{equation}
To use $\mathsf M=\mathsf P$ in Eq.~\eqref{eq:polarKW}, we show
that the columns are orthogonal and have the same nonzero
length. The polar decomposition then only requires a
scalar normalization.

For $z=\xi^2$ on the unit circle,
the vectors $(\pm\xi,1)^{\mathsf T}$ form an orthogonal
basis with both lengths equal to $\sqrt2$.
Writing $b'(k)\pm\xi a'(k)$ in terms of $a(k),b(k)$ gives
\begin{equation}
 \mathsf P(z)\begin{pmatrix}\pm\xi\\1\end{pmatrix}
 =\begin{pmatrix}F(\pm\xi)\\G(\pm\xi)\end{pmatrix}.
 \label{eq:Peigenimages}
\end{equation}
Here $F,G$ are the coprime Laurent polynomials specifying
the primed variables. The two images are nonzero eigenvectors
of the unitary $\mathsf K(z)$ with distinct eigenvalues
$\pm\xi^{-1}$ and are therefore orthogonal.
It remains to compare
the lengths of these eigenvectors.

Orthogonality gives
\begin{equation}
 F(\xi^{-1})F(-\xi)+G(\xi^{-1})G(-\xi)=0,
\end{equation}
since complex conjugation on the circle replaces $\xi$ by
$\xi^{-1}$. This Laurent-polynomial identity gives two
expressions for the same rational function,
\begin{equation}
 \frac{G(-\xi)}{F(-\xi)}=-\frac{F(\xi^{-1})}{G(\xi^{-1})}.
\end{equation}
Both fractions are in lowest terms because the substitutions
$\xi\mapsto-\xi$ and $\xi\mapsto\xi^{-1}$ preserve coprimality.
For each fraction, multiply the numerator and denominator
by the same power of $\xi$ so that both become polynomials
and at least one has a nonzero constant term. This gives
two reduced fractions of ordinary polynomials. By uniqueness
of the reduced form, the two numerators and the two
denominators differ by the same nonzero constant factor. Undoing the two rescalings
replaces this constant by a monomial $c\xi^n$, giving
\begin{equation}
 \begin{pmatrix}F(-\xi)\\G(-\xi)\end{pmatrix}
 =c\xi^n\begin{pmatrix}G(\xi^{-1})\\-F(\xi^{-1})\end{pmatrix}.
 \label{eq:Peigenpair}
\end{equation}

On the unit circle, $|\xi^n|=1$ and
$|F(\xi^{-1})|=|F(\xi)|$, and similarly for $G$.
Taking norms in Eq.~\eqref{eq:Peigenpair}, we find that the
eigenvector at $-\xi$ is $|c|$ times as long as the one at
$\xi$. Applying the same equation at $-\xi$ gives the same
factor $|c|$ in the reverse direction. Hence $|c|^2=1$,
and the two lengths are equal.

In Eq.~\eqref{eq:Peigenimages}, $\mathsf P(z)$ thus maps two
orthogonal vectors of length $\sqrt{2}$ to two orthogonal
vectors of equal length. Hence $\mathsf P(z)$ is proportional
to a unitary matrix, so
\begin{equation}
 \mathsf P(z^{-1})^{\mathsf T}\mathsf P(z)=g(z)\mathsf I ,
 \label{eq:scalarP}
\end{equation}
where $g$ is the squared norm of either column of $\mathsf P$.
It is a Laurent polynomial strictly positive on the unit
circle.

In the basis $\mathsf P/\sqrt{g}$, the coefficient matrix
of the primed variables is $\sqrt{g}\,\mathsf I$. Since
$\sqrt{g}$ need not be a Laurent polynomial, we use the
phase freedom to replace it by a polynomial.

By the scalar Fej\'er--Riesz theorem~\cite{dritschelrovnyak},
there is a unique polynomial $q$ with $q(0)>0$ and no zeros
in the open unit disk such that $|q(z)|^2=g(z)$ on the
circle. Strict positivity of $g$ excludes zeros on the
circle as well. Since $g$ has real coefficients,
$\overline{q(\bar z)}$ satisfies the same conditions.
Uniqueness gives real coefficients for $q$, so
$g(z)=q(z^{-1})q(z)$.
Multiplying the unitary factor by the phase $|q|/q$ on
the circle gives our choice of basis,
\begin{equation}
 \mathsf U_0=\frac{|q|}{q}\frac{\mathsf P}{\sqrt{g}}
 =\frac{\mathsf P}{q},\qquad
 \mathsf U_0^{-1}\mathsf P=q\mathsf I .
 \label{eq:polynomialbasis}
\end{equation}
Each primed variable is therefore a finite sum of
translates of a single Majorana in the new basis.

If the entries of $\mathsf K$ are Laurent polynomials,
the duals of $a_j$ and $b_j$ both have finite support.
By Appendix~\ref{app:generators}, we can therefore express
$a_j$ and $b_j$ as finite linear combinations of
$a'_{j+r}$ and $b'_{j+r}$. In Fourier space, each shift
by $r$ contributes a factor $z^r$. These finite sums of
powers of $z$ are precisely the entries of $\mathsf P^{-1}$,
since the expansion reverses Eq.~\eqref{eq:primedFourierP}.
Inverting Eq.~\eqref{eq:scalarP} gives
\begin{equation}
 \mathsf P(z)^{-1}\bigl[\mathsf P(z^{-1})^{-1}\bigr]^{\mathsf T}=g(z)^{-1}\mathsf I .
\end{equation}
Thus $1/g$ is also a Laurent polynomial. Hence $g$ is a
monomial, and $g(z^{-1})=g(z)$ makes it constant.
Uniqueness then makes $q$ constant, so
$\mathsf U_0$ has Laurent-polynomial entries.

\textit{Choosing the signs and shifts of the Majoranas.}
We now have $\mathsf K\mathsf U_0=\mathsf U_0\mathsf K_0$.
To implement this basis change on spins we can still shift
the Majoranas and adjust their signs.

On a ring, spin flip is proportional to the ordered product
of all $2L$ Majoranas. An orthogonal transformation multiplies
this product by its determinant. In momentum space the
determinants at $z$ and $\bar z$ multiply to one, since
$\mathsf U_0(\bar z)=\overline{\mathsf U_0(z)}$. Only the
unpaired momenta $z=\pm1$ can therefore reverse the parity.
We want determinant $+1$ at both.

On the infinite chain we will generate the change of basis
by local spin evolution. To write the determinant as the
exponential of a periodic function, its phase must return
to its initial value after one trip around the circle.
For a continuous choice of phase, let $m$ count its winding,
\begin{equation}
 \det\mathsf U_0(e^{ik})=e^{i\phi(k)},\qquad
 \phi(k+2\pi)-\phi(k)=2\pi m .
\end{equation}

We can cancel this winding by applying the ordinary KW
shift $m$ times. Each step multiplies
$\mathsf U_0$ on the right by $\mathsf K_0$, so it preserves
the KW relation and multiplies the determinant by $-z^{-1}$.
The shift leaves the determinant unchanged
at $z=-1$. To fix this sign as well, let
$\sigma=\det\mathsf U_0(-1)=\pm1$ and set
\begin{equation}
 \mathsf C=\operatorname{diag}(1,\sigma)\mathsf K_0^m,
 \qquad \mathsf U=\mathsf U_0\mathsf C .
 \label{eq:correctedbasis}
\end{equation}
The diagonal factor changes the sign of every other
Majorana when $\sigma=-1$. Since
\begin{equation}
 \mathsf K_0\begin{pmatrix}1&0\\0&\sigma\end{pmatrix}
 =\begin{pmatrix}0&\sigma\\z^{-1}&0\end{pmatrix}
 =\sigma\begin{pmatrix}1&0\\0&\sigma\end{pmatrix}\mathsf K_0 ,
\end{equation}
we have $\mathsf K\mathsf U=\sigma\mathsf U\mathsf K_0$.
The sign drops out of every even product.

It remains to check $z=1$. Since $\det\mathsf U$ has zero
winding and equals one at $z=-1$, it admits an analytic
logarithm on a smaller annulus with value zero at $-1$.
This choice fixes the branch uniquely, so the logarithm
respects complex conjugation. Its value at $z=1$ is
therefore real. Unitarity makes it purely imaginary as
well, so it vanishes and $\det\mathsf U(1)=1$.

\subsection{Implementing the change of spin basis}
\label{app:KWbasis}

\textit{Finite rings.}
In the sector of spin-flip parity $p=\pm1$, we sample
$\mathsf U$ at $z^L=-p$. The determinant calculation above
puts the resulting real orthogonal transformation in
$\mathrm{SO}(2L)$ on either grid. We can therefore decompose
it into plane rotations. A rotation of $\chi_i,\chi_j$
through an angle $\theta$ is implemented by
$\exp(\theta\chi_i\chi_j/2)$, which preserves parity.
Restricting the product of these unitaries to the sector
$p$ and taking the direct sum over $p$ gives the spin
unitary $U_{\mathsf K,L}$.

\subsubsection{Finite-depth circuits}

On the infinite chain we seek a circuit of rotations of
the pairs $(a_{j+r},b_j)$ at finitely many offsets $r$.
The key is to show that no net shift of a Majorana
sublattice remains after factoring $\mathsf U$.

When $\mathsf K$ has Laurent-polynomial entries, so do
$\mathsf U$ and $\mathsf U(z)^{-1}=\mathsf U(z^{-1})^{\mathsf T}$. Thus
$\det\mathsf U$ and its reciprocal are Laurent polynomials,
so $\det\mathsf U=cz^r$. Zero winding gives $r=0$, and
$\det\mathsf U(1)=1$ gives $c=1$.

We use the factorization of paraunitary matrices in one
variable~\cite{vaidyanathan1993,su2022}. Since $\mathsf U$
has real Laurent coefficients and is unitary on the circle,
it factors into a constant orthogonal matrix and factors
\begin{equation}
 \mathsf I-\Pi+z^{\pm1}\Pi ,
\end{equation}
where each $\Pi$ is a real orthogonal projection.
At $z=1$ all these factors are the identity, so the constant
matrix is $\mathsf U(1)\in\mathrm{SO}(2)$.
Splitting each projection into mutually orthogonal rank-one
projections splits its factor into the corresponding product.
For each rank-one projection, the corresponding factor
is conjugate by a constant rotation to $\mathsf S_a^{\pm1}$,
where $\mathsf S_a=\operatorname{diag}(z,1)$
shifts only the $a$ Majoranas by one site to the right.

Since $\det\mathsf S_a=z$ and $\det\mathsf U=1$, the shift
exponents sum to zero. For a constant rotation $\mathsf O$,
\begin{equation}
 \mathsf S_a^r\mathsf O
 =(\mathsf S_a^r\mathsf O\mathsf S_a^{-r})\mathsf S_a^r .
\end{equation}
Moving all shifts to the right thus leaves only rotations
$\mathsf S_a^r\mathsf O\mathsf S_a^{-r}$.

Conjugating by $\mathsf S_a^r$ shifts the $a$ Majorana
in each on-site rotation from $j$ to $j+r$. The resulting
gates $\exp(\theta a_{j+r}b_j/2)$ commute for different
$j$ because the pairs share no Majoranas. Each gate
preserves spin flip and acts on the spin interval between
$j$ and $j+r$. Grouping $j$ modulo $|r|+1$ gives disjoint
intervals in each layer, hence a finite-depth circuit.

\subsubsection{Spin evolution with exponentially decaying interactions}

To generate $\mathsf U$ in finite time, we factor it into
exponentials. Each exponent must be analytic near the
circle, anti-Hermitian on it, and have real Laurent
coefficients. In position space it then generates a
rotation with exponentially decaying couplings. We first separate the phase using the periodic
logarithm constructed above,
\begin{equation}
 \mathsf U=e^\ell\mathsf V,\qquad
 \ell=\tfrac12\log\det\mathsf U,\qquad \det\mathsf V=1 .
\end{equation}
The scalar part $\ell\mathsf I$ already has the required
properties. For $\mathsf V\in\mathrm{SU}(2)$ the two
eigenvalues are $e^{\pm i\theta}$. The principal logarithm
is analytic near the circle unless an eigenvalue reaches
$-1$, in which case both do and $\mathsf V=-\mathsf I$.

Suppose $\mathsf V(e^{ik})$ has a nonreal entry at some
momentum. Then $\mathsf V(e^{ik})$ is
real at only finitely many $k$ modulo $2\pi$, by real
analyticity. Choose $\mathsf O\in\mathrm{SO}(2)$ distinct
from $-\mathsf V(e^{ik})$ at those momenta. Then
$\mathsf O^{-1}\mathsf V$ never equals $-\mathsf I$ on the
circle. Its principal logarithm is analytic on a smaller
annulus, anti-Hermitian on the circle, and has real Laurent
coefficients because it respects complex conjugation.

If $\mathsf V(e^{ik})$ is real for all $k$, it is a planar
rotation. Its real Laurent coefficients imply
$\mathsf V(e^{-ik})=\mathsf V(e^{ik})$. We can therefore
choose a continuous rotation angle on $[0,\pi]$ and extend
it evenly to $[-\pi,\pi]$. This periodic angle is real
analytic since local choices differ by multiples of $2\pi$.
Multiplying it by the real antisymmetric generator of
planar rotations gives a logarithm directly.

\textit{From Majorana rotations to spin evolution.}
Consider one exponential at a time. Its exponent in
position space is a real antisymmetric matrix $A$ indexed
by $\chi_{2j-1}=a_j$ and $\chi_{2j}=b_j$. Analyticity
gives exponential decay of $A_{pq}$ with separation.
On a finite interval $I$, the rotation generated by the
restriction $A_I$ is implemented as in
Sec.~\ref{sec:periodicKW} by
\begin{equation}
 \exp\!\left(\frac14\sum_{p,q}(A_I)_{pq}\chi_p\chi_q\right).
\end{equation}
Each bilinear is a spin string between its endpoints and
preserves spin flip. At fixed separation the number of such
strings containing a given site grows only linearly with
the separation, so their total strength still decays
exponentially.

Extend $A_I$ by zero outside $I$. As $I$ grows, $A_I$ converges strongly to $A$ and
$\|A_I\|\le\|A\|$. The exponential series then gives
$e^{A_I}v\to e^A v$ in $\ell^2$ for every fixed $v$.
For a real linear combination of Majoranas the operator
norm equals the $\ell^2$ norm of its coefficients, by the
anticommutation relations. Hence the evolution of every
fixed even product converges in operator norm to the
prescribed change of basis.

\textit{Locality for all spin operators.}
The Majorana calculation identifies the action on even
operators. To control the spread of an arbitrary spin
operator, including an odd one, we use the Lieb--Robinson
bound~\cite{ranard2022converse} directly on the spin
evolution. Let $O$ have unit norm and support on an
interval $I$. At fixed time the commutator of $O(t)$
with a Pauli matrix at $j$ is bounded by
$C|I|e^{-\mu\,\mathrm{dist}(j,I)}$.

To restrict $O(t)$ to $I$ enlarged by $r$ sites at each
end, average over the four Pauli conjugations at each
site $j$ outside this larger interval,
\begin{equation}
 \frac{O(t)+X_jO(t)X_j+Y_jO(t)Y_j+Z_jO(t)Z_j}{4}.
\end{equation}
This removes every Pauli string acting nontrivially at $j$.
For each Pauli matrix $P$ the change is
$PO(t)P-O(t)=[P,O(t)]P$. The averages commute and are
norm contractions, so the errors sum to at most
$C'|I|e^{-\mu r}$. The same bound holds for the inverse
evolution by reversing time. The constant rotation
$\mathsf O$, when needed, acts separately on each site.

\subsubsection{Why \texorpdfstring{$u_j$ and $v_j$}{u and v} must decay exponentially}

By Eq.~\eqref{eq:localitycommutator}, it suffices to bound
the commutator of $\KW(X_0)$ with a distant $a_j$. We use
\begin{equation}
 \KW(X_0)=\mathcal U\bigl(\KW_0(\mathcal U^{-1}(X_0))\bigr).
\end{equation}

Suppose $\mathcal U$ and $\mathcal U^{-1}$ are exponentially
localized. First approximate $\mathcal U^{-1}(X_0)$ on
$[-r,r]$ with error at most $Ce^{-\mu r}$. Averaging with
its spin flip keeps the approximation even without increasing
the error. Ordinary KW duality then enlarges the support
by at most one site at each end and preserves the error
norm. Finally, applying $\mathcal U$ to this approximation
on $2r+3$ sites and allowing another $r$ sites at each end
costs at most $O((1+r)e^{-\mu r})$ in error. Averaging
again with the spin flip gives an even approximation to
$\KW(X_0)$ of radius $2r+1$.

For $|j|>2r+1$ the even approximation commutes with $a_j$.
Only the error $E$ contributes to the commutator in
Eq.~\eqref{eq:localitycommutator}. Since $\|a_j\|=1$,
\begin{equation}
 \sqrt{u_j^2+v_j^2}
 =\tfrac12\|[E,a_j]\|
 \le\|E\|=O((1+r)e^{-\mu r}).
\end{equation}
Taking $r=\lfloor |j|/3\rfloor$ for $|j|>3$ gives
exponential decay of both $u_j$ and $v_j$.

\subsection{Finite range and spectra on a ring}
\label{app:paircomparison}

For rational $\mathsf K$, why does a finite-range dual pair
remain finite range even when individual operators acquire
infinite tails? By Appendix~\ref{app:complete} we need only
consider products of primed variables and a quadratic pair.

For the products it suffices to express each primed
variable in the new basis. By Eqs.~\eqref{eq:polynomialbasis}
and~\eqref{eq:correctedbasis},
$\mathsf U=\mathsf P\mathsf C/q$. Thus the coefficient
matrix of the primed variables in this basis is
\begin{equation}
 \mathsf U^{-1}\mathsf P=\mathsf C^{-1}\mathsf U_0^{-1}\mathsf P=q\mathsf C^{-1}.
\end{equation}
The matrix $\mathsf C^{-1}$ only shifts Majoranas along
the sequence and changes their signs. Multiplication by the polynomial
$q$ adds finitely many translates. Hence the products have
finite support, including all terms generated by reordering.

For a quadratic coupling matrix $\mathsf H$, the scalar
factors $q$ and $1/q$ cancel in
$\mathsf U^{-1}\mathsf H\mathsf U$. The only factor that
could introduce infinite tails is $\mathsf P^{-1}$ in
$\mathsf P^{-1}\mathsf H\mathsf P$. As in
Eq.~\eqref{eq:primedFourierP}, applying $\mathsf P^{-1}$
expresses each column of $\mathsf H\mathsf P$ in the primed
basis. By Appendix~\ref{app:generators}, this expansion
is finite if the column and its dual both have finite
support.

Here we use finite range on both sides of the duality.
Both $\mathsf H$ and $\mathsf P$ have Laurent-polynomial
entries. For the KW images of the columns of
$\mathsf H\mathsf P$, Eq.~\eqref{eq:matrixquadraticdual} gives
\begin{equation}
 \mathsf K\mathsf H\mathsf P
 =\mathsf H^{\rm dual}\mathsf K\mathsf P
 =\mathsf H^{\rm dual}\mathsf P\mathsf K_0 .
\end{equation}
The right-hand side also has Laurent-polynomial entries
because $\mathsf H^{\rm dual}$ is finite range.
Consequently $\mathsf P^{-1}\mathsf H\mathsf P$ has
Laurent-polynomial entries, and so does
\begin{equation}
 \mathsf U^{-1}\mathsf H\mathsf U
 =\mathsf C^{-1}(\mathsf P^{-1}\mathsf H\mathsf P)\mathsf C
\end{equation}
since $\mathsf C$ and $\mathsf C^{-1}$ only implement
shifts and sign changes along the Majorana sequence.
The same argument applies with the two Hamiltonians
exchanged. In the new basis $\mathsf K$ acts as
$\sigma\mathsf K_0$, so ordinary KW duality exchanges the
two Hamiltonians because the sign cancels on even products.

Finally, the transformed bulk couplings are independent of
both the ring length $L$ and the parity $p$. Closing each
spin chain on a ring gives the boundary signs $z^L=-p$ in
the two sectors (Sec.~\ref{sec:periodicKW}). Thus, once
the original and transformed densities fit on the ring,
the two parity blocks for each transformed Hamiltonian
belong to a single finite-range spin chain. Conjugation by
$U_{\mathsf K,L}$ preserves each Hamiltonian's spectrum,
including multiplicities, separately in each sector.

\section{Existence of a gapped self-dual chain}
\label{app:construction}

We prove that $H_{\mathsf K}$ in Sec.~\ref{sec:gsconstraints}
has exactly three ground states and a uniform spectral gap
on sufficiently large rings. We first identify the three
states in the ordinary KW basis. We then bound the energy
from below by comparison with the O'Brien--Fendley model
at its frustration-free point~\cite{obrienfendley}.

\subsection{Projectors and ground states}

For the primed variables obtained from the reduced fraction
$G/F$ in Eq.~\eqref{eq:generatorratio}, the two columns of
their coefficient matrix $\mathsf P(z)$ have the same
length $|q(z)|$ on the unit circle. We choose the real
polynomial $q(z)=\sum_t q_tz^t$ with no zeros in the closed
unit disk as in Appendix~\ref{app:comparison}.
Let $g_j$ be the coefficient of $z^j$ in $g(z)=q(z^{-1})q(z)$.
The normalization $(\chi'_n)^2=1$ in Sec.~\ref{sec:gsconstraints}
gives $g_0=\sum_t q_t^2=1$. Comparing coefficients
of $z^j$ in Eq.~\eqref{eq:scalarP} then gives the bulk anticommutators
\begin{equation}
 \{\chi'_n,\chi'_{n+2j}\}=2g_j,\qquad
 \{\chi'_n,\chi'_{n+2j+1}\}=0 .
\end{equation}
Thus $(i\chi'_n\chi'_{n+1})^2=1$ and $P_n^2=P_n$.
Any fixed odd $r\ge 2\deg q+3$ suffices. Indeed, $g_j=0$
for $j>\deg q$, so $P_n$ commutes with $P_{n+s}$ for all
$s\ge r-1$ in the bulk.
On the ring we use the boundary signs of
Sec.~\ref{sec:periodicKW} when an index crosses the seam.

In the ordinary KW basis, the field and bond projectors
can both be written as $f_n^\dagger f_n$. Indeed, for
\begin{equation}
 f_n=\frac{\chi_n-i\chi_{n+1}}{2}
\end{equation}
we have
\begin{equation}
 f_{2j-1}^\dagger f_{2j-1}=\frac{1-X_j}{2},\qquad
 f_{2j}^\dagger f_{2j}=\frac{1-Z_jZ_{j+1}}{2}.
 \label{eq:fieldbondprojections}
\end{equation}
The projectors $P_n$ of Sec.~\ref{sec:gsconstraints} take
the same form in this basis, with $f_n$ replaced by
\begin{equation}
 f_n(q)=\sum_t q_t f_{n+2t}.
 \label{eq:localmodes}
\end{equation}
To see this, recall that the coefficient matrix of the
primed variables in the ordinary KW basis is
$\mathsf U^{-1}\mathsf P=q\mathsf C^{-1}$
(Appendix~\ref{app:paircomparison}). The factor $q$ gives
the sum in Eq.~\eqref{eq:localmodes}. The matrix
$\mathsf C^{-1}$ shifts the indices and multiplies each
adjacent bilinear by $\sigma$. This cancels the sign $u(-1)$
in $P_n$. Indeed, at $z=-1$ the rotations $\mathsf U(-1)$
and $\mathsf K_0(-1)$ commute, so
$\mathsf K\mathsf U=\sigma\mathsf U\mathsf K_0$ gives
$\mathsf K(-1)=\sigma\mathsf K_0(-1)$ and hence $\sigma=u(-1)$.

Denote the transformed projectors by $P'_n$, absorbing
the common shift into the index $n$. In the notation
of Sec.~\ref{sec:gsconstraints},
\begin{equation}
 \begin{aligned}
 H'_L&=U_{\mathsf K,L}^\dagger H_{\mathsf K}U_{\mathsf K,L}
     =\sum_n P'_n P'_{n+r},\\
 P'_n&=f_n(q)^\dagger f_n(q).
 \end{aligned}
 \label{eq:ordinaryprojectors}
\end{equation}
The expansion of $f_n(q)$ in Eq.~\eqref{eq:localmodes} mixes only indices of the
same parity. Thus for odd $n$ every summand annihilates
the $+X$ product state, and for even $n$ every summand
annihilates both $Z$-polarized product states.
Since $r$ is odd and $P'_n$ and $P'_{n+r}$ commute,
the three states minimize every term of $H'_L$.
Their images under $U_{\mathsf K,L}$ are ground states
of $H_{\mathsf K}$.

\subsection{Transferring the gap to the deformed chain}
\label{app:refgap}

Our reference is the frustration-free O'Brien--Fendley
chain, obtained by setting $q=1$ and $r=3$ in
Eq.~\eqref{eq:ordinaryprojectors},
\begin{equation}
 H_{\rm ref}=\sum_n(f_n f_{n+3})^\dagger(f_n f_{n+3})
 =\tfrac12[L+H_{\alpha=0}(0,1/2)].
\end{equation}
To establish a uniform gap for the reference chain, we
compare it with a parent Hamiltonian for the three product
states. On an open chain of four sites, the zero-energy
constraints equate the
amplitudes of configurations related by flipping a spin next
to an antiparallel pair. These flips connect all 14 nonconstant
configurations, so the kernel is spanned by the two $Z$-polarized
states and the $+X$ product state. Summing this four-site
Hamiltonian over all its translates on the open chain gives a
parent Hamiltonian for the three product states. Since they
are linearly independent on two sites, the standard results
for matrix product states~\cite[Theorems~IV.15 and IV.18]{cirac2021}
give a uniform gap above their span. Each term of the open chain occurs once or twice in the
sum, so the open chain has the same kernel and at least half
the gap. Closing the ring adds positive terms that annihilate
all three states.

Since $H'_L$ annihilates the three product states, it
suffices to prove
\begin{equation}
 \langle H_{\rm ref}\rangle\le C\langle H'_L\rangle+o(1)
 \label{eq:gapcomparison}
\end{equation}
uniformly over normalized states $|\psi\rangle$ of either
spin-flip parity, with $C$ independent of $L$. On the
orthogonal complement of the three states the left side
is bounded below by the reference gap.

The local factors in $H_{\rm ref}$ are $f_n$, whereas
$H'_L$ uses $f_n(q)$. Since $q$ has no zeros in the closed
unit disk, Eq.~\eqref{eq:localmodes} has the inverse
\begin{equation}
 f_n=\sum_{t\ge0}w_t f_{n+2t}(q),\qquad
 \frac1{q(z)}=\sum_{t\ge0}w_t z^t .
\end{equation}
The shifts in this expansion change the distance between
projectors. Replacing the separation $r$ in $H'_L$ by
$d$ with $r\le d\le L$ gives the energy
\begin{equation}
 E(d)=\sum_n\|P'_n P'_{n+d}|\psi\rangle\|^2,\qquad
 E(r)=\langle H'_L\rangle .
\end{equation}
Since $w_t$ decays exponentially, it will suffice to bound
$E(d)$ by a polynomial in $d$ times $E(r)$ for large odd $d$.

\textit{Reduction to separated projectors.}
Two adjacent projectors obey
\begin{equation}
 P'_j+P'_{j+1}\ge\delta,\qquad
 \delta=1-\sqrt{(1-g_1)/2}>0 ,
 \label{eq:adjacentlower}
\end{equation}
since $(1-P'_j-P'_{j+1})^2=(1-g_1)/2$ and $|g_1|<1$
by strict Cauchy--Schwarz.
Fix a large odd $s$ and apply this bound at $j=n-s$
to $f_n f_{n+3}|\psi\rangle$. Both projectors commute with
both factors. Since the factors anticommute and have norm one,
dropping $f_{n+3}$ in the first term
and $f_n$ in the second gives
\begin{equation}
 \begin{aligned}
 \delta\langle H_{\rm ref}\rangle&\le S(s)+S(s+2),\\
 S(d)&=\sum_n\|f_n P'_{n-d}|\psi\rangle\|^2 .
 \end{aligned}
 \label{eq:referencecompare}
\end{equation}
For $d=s,s+2$, the inverse expansion and the triangle
inequality give
\begin{equation}
 \sqrt{S(d)}\le\sum_{d+2t\le L}|w_t|\sqrt{E(d+2t)}
 +\sqrt{2L}\sum_{d+2t>L}|w_t| .
\end{equation}
Here $\|f_j(q)|\phi\rangle\|=\|P'_j|\phi\rangle\|$,
and the two projectors commute for $d+2t\le L$.
The tail is exponentially small in $L$. Since
$\sum_t |w_t|(d+2t)^{\nu/2}$ converges for any fixed $\nu$,
Eq.~\eqref{eq:gapcomparison} follows once we show that
\begin{equation}
 E(d)\le C' d^\nu E(r)
 \label{eq:distancecontrol}
\end{equation}
for all sufficiently large odd $d\le L$, with $C',\nu$
independent of $d$ and $L$.

\textit{Bounding the cost of separation.}
We split a long interval into two shorter ones using
Eq.~\eqref{eq:adjacentlower} again. For $d=a+b\pm1\le L$
with $a,b\ge r$, the adjacent projectors at $n+a$ and
$n+a\pm1$ commute with both endpoint projectors at $n$
and $n+d$. Apply the bound to $P'_nP'_{n+d}|\psi\rangle$.
Dropping the right endpoint in the first term and the
left endpoint in the second leaves separations $a$ and $b$.
Summing over $n$ yields
\begin{equation}
 \delta E(a+b\pm1)\le E(a)+E(b).
\end{equation}
Combining $k$ copies of $r$ gives every odd distance
between $kr-(k-1)$ and $kr+(k-1)$. These intervals cover
all sufficiently large odd distances. Splitting the copies
as evenly as possible at each step takes at most
$\lceil\log_2 k\rceil$ steps along any branch, each costing
at most $2/\delta$. This proves Eq.~\eqref{eq:distancecontrol}
and hence Eq.~\eqref{eq:gapcomparison}.

Thus $H'_L$ has a uniform gap above exactly three ground
states on sufficiently large rings. Conjugation by
$U_{\mathsf K,L}$ preserves the gap and the spin-flip
parities, giving two even ground states and one odd ground
state for $H_{\mathsf K}$.

\section{Ground-state counting on even and odd rings}
\label{app:odd}

Consider the Hamiltonian on a ring of $L\ge4$ spins
\begin{equation}
 \begin{aligned}
 H_{\rm AF}=\frac14\sum_{j=1}^L\big[&
 (1+X_j)(1+Z_{j+1}Z_{j+2})\\
 &+(1+Z_jZ_{j+1})(1+X_{j+2})\big].
 \end{aligned}
 \label{eq:afparent}
\end{equation}
Ordinary KW duality exchanges the two terms after
summing over translations.

Each term is a product of two commuting projectors.
The field projectors $(1+X_j)/2$ annihilate the product state
$\lvert{-}\rangle^{\otimes L}$, where $X\lvert{-}\rangle=-\lvert{-}\rangle$.
The bond projectors $(1+Z_jZ_{j+1})/2$ vanish on antiparallel
neighbors, so the two N\'eel patterns
\begin{equation}
 {\uparrow}{\downarrow}{\uparrow}{\downarrow}\cdots
 \qquad\text{and}\qquad
 {\downarrow}{\uparrow}{\downarrow}{\uparrow}\cdots
\end{equation}
give two more ground states on even rings. On odd rings
neither pattern closes. The gap remains open in both cases,
so the number of asymptotically degenerate ground states
depends on the parity of $L$~\cite{noteoddlength},
\begin{equation}
 \dim\ker H_{\rm AF}=
 \begin{cases}
  3 & \text{for even } L,\\
  1 & \text{for odd } L.
 \end{cases}
\end{equation}

Cut the ring by dropping all terms crossing one bond.
Conjugating by $\prod_j Z_j$ and then by $X_j$ on alternate
sites maps the open chain to the frustration-free
O'Brien--Fendley model. By Appendix~\ref{app:refgap},
the open chain has a uniform gap and its ground space is
spanned by $\lvert{-}\rangle^{\otimes L}$ and the two configurations alternating
along the chain. For even $L$, restoring the omitted positive
terms preserves all three states and cannot lower the gap.

For odd $L$, consider two different cuts, one at a time.
In each alternating configuration the spins are parallel
only across the cut. The four configurations from the two cuts
are therefore mutually orthogonal. Since $\lvert{-}\rangle^{\otimes L}$ has
nonzero amplitude on every configuration in the $Z$ basis,
the two open-chain ground spaces intersect only in the span
of $\lvert{-}\rangle^{\otimes L}$. This proves uniqueness on the ring.

Suppose the gap vanished along a sequence of odd rings.
Since cutting the ring removes only positive terms, the
energy of the normalized first excited states would tend
to zero for each of the two open-chain Hamiltonians. The uniform open-chain gap would force
these states to approach both ground spaces in norm.
The excited states are orthogonal to $\lvert{-}\rangle^{\otimes L}$, whose
overlap with each alternating configuration has magnitude
$2^{-L/2}$. They would therefore have to approach the span
of the two alternating configurations for each cut.
These spans are orthogonal, which is impossible.

\section{Finite-range dual pairs on a ring}
\label{app:ringpairs}

The long-range contributions to $\KW(H)$ may cancel only
after summing over translations. To see why this cancellation
remains exact in the ring identity $\D H_L=H_L^{\rm dual}\D$
of Eq.~\eqref{eq:pairintertwining}, consider
a product of $N$ Fourier components of Majorana operators
at momenta $k_1,\ldots,k_N$. On the infinite chain, the
sum over translations selects
\begin{equation}
 k_1+\cdots+k_N=0\pmod{2\pi}.
\end{equation}
For each such choice of momenta, the identity
$\KW(H)=H^{\mathrm{dual}}$ means that transforming the
$N$ factors in $H$ by their respective matrices
$\mathsf K(e^{ik_i})$ gives the corresponding coefficients
of $H^{\mathrm{dual}}$.

On the ring, each local term in either Hamiltonian fits
within $L$ consecutive sites, so no two distinct Majoranas
in it are identified. We therefore evaluate the same
coefficient functions at the discrete momenta allowed by
the boundary conditions. In the even sector these satisfy
$e^{ik_iL}=-1$. Since spin-flip invariance makes $N$ even,
\begin{equation}
 e^{i(k_1+\cdots+k_N)L}=(-1)^N=1.
\end{equation}
The sum over $L$ translations thus selects the same
zero total momentum as on the infinite chain.

By Eq.~\eqref{eq:KWunitary}, $V$ acts on the Fourier components
$(a(k),b(k))$ by the same matrix $\mathsf K(e^{ik})$ at
each allowed momentum $k$. Hence
$VH_LV^\dagger=H_L^{\mathrm{dual}}$ in the even sector.
Applying $\D O=(VOV^\dagger)\D$ from Sec.~\ref{sec:periodicKW}
to $O=H_L$ gives Eq.~\eqref{eq:pairintertwining}, since
$\D$ annihilates odd states.

\section{Spin correlations and phase boundaries}
\label{app:numerics}

\subsection{Identifying the ordered and disordered states}
\label{app:response}

As in Sec.~\ref{sec:coexistence}, we diagonalize the longitudinal
magnetization $M=L^{-1}\sum_j Z_j$ within the subspace
spanned by the three lowest energy eigenstates. We compare
the spin correlation across half the ring in the three
resulting states. We use exact diagonalization of $H_\alpha(0,J_3)$ at
$\alpha=0.2$ on rings of $L=12,14,16,18$ sites. The strong-coupling data use
$J_3=0.50$, the frustration-free coupling of the undeformed
O'Brien--Fendley model~\cite{obrienfendley}.
Figure~\ref{fig:ffresponse}(a) uses $J_3=0.30$.

At strong coupling and zero field, each magnetized state
has $|\langle Z_jZ_{j+L/2}\rangle|$ between $0.88$ and $0.89$
on all four rings and $\langle Q_-\rangle\simeq-0.83$
for $L=18$. In the nonmagnetic state, the correlation
magnitude is below $0.02$ on all four rings and
$\langle Q_-\rangle\simeq+0.83$ for $L=18$.

For the interacting Majorana chain $H_\alpha(J_2,0)$ at
$L=18$ and $(\alpha,-J_2)=(-0.4,5)$, $(-0.3,8)$ and
$(-0.2,12)$, $|\langle Z_jZ_{j+L/2}\rangle|$
ranges from $0.61$ to $0.73$ in the magnetized pair and stays
below $0.02$ in the nonmagnetic state.

\subsection{Tricritical couplings and central charges}
\label{app:boundary}

The two estimates of the tricritical coupling from gap ratios
agree more closely in the O'Brien--Fendley model than in the
interacting Majorana chain. Near both phase boundaries the
central charge is consistent with tricritical Ising theory.

To locate the boundaries in Fig.~\ref{fig:interactingphasediagrams}
we use the gap ratios~\cite{obrienfendley,cardy1986}
\begin{equation}
 R_1=\frac{E^{\mathrm{tw}}_{-,0}-E_{+,0}}{E_{+,1}-E_{+,0}},\qquad
 R_2=\frac{E_{-,0}-E_{+,0}}{E_{+,1}-E_{+,0}}.
 \label{eq:tciratios}
\end{equation}
At zero momentum on a periodic ring, $E_{+,0},E_{+,1}$ are the
two lowest energies in the even sector and $E_{-,0}$ is the lowest
energy in the odd sector.
With a spin-flip twist ($X$ periodic, $Y,Z$ antiperiodic),
each translation flips the spin crossing the seam. After $L$
steps every spin has been flipped once, so $e^{ikL}=-1$ in
the odd sector. We denote the lowest energy in this sector at
$k=\pi/L$ by $E^{\mathrm{tw}}_{-,0}$.

Tricritical Ising theory predicts the limiting ratios
$R_1=7/2$ and $R_2=3/8$~\cite{obrienfendley,cardy1986}.
On each ring we locate the coupling at which each ratio
reaches its predicted value. At $L=22$ the larger estimate exceeds
the smaller by less than $1\%$ in the O'Brien--Fendley model
at $\alpha=0.2$ and by about $14\%$ in the interacting Majorana
chain at $\alpha=-0.2$.

For each gap ratio we fit the estimated tricritical coupling
linearly in $L^{-1.8}$ using exact diagonalization for even
$L$ from 14 to 22. The circles in Fig.~\ref{fig:interactingphasediagrams}
show the mean of the two intercepts at $L^{-1.8}=0$.
The gray bands span the intercepts from both ratios when we
vary the smallest size ($14$ or $16$) and the exponent of $1/L$
($1.5,1.8,2.0,2.5$ in both panels and also $1.0$ in panel b).
At $\alpha=0.2$ in (a) the band spans $J_3=0.3676$--$0.3692$.

As an independent check, we estimate the central charge $c$ by
fitting the von Neumann entropy of $\ell$ consecutive spins on
a ring of length $L$ to the periodic-chain formula~\cite{calabresecardy2004}
\begin{equation}
 S(\ell)=\frac{c}{3}\log\left[\frac{L}{\pi}
 \sin\left(\frac{\pi\ell}{L}\right)\right]+\mathrm{const}.
\end{equation}
The Ising and tricritical Ising values are $1/2$ and $7/10$,
respectively.

For the O'Brien--Fendley model at $\alpha=0.2$ and
$L=32$, fits over subsystem lengths $8$--$24$ and $12$--$20$
give $0.515$--$0.519$ at $J_3=0.30$ and $0.709$--$0.712$ at
$J_3=0.369$. For the interacting Majorana chain at $L=22$,
fits over subsystem lengths $6$--$16$ near the boundary give
$0.699$ to $0.713$ across the deformations in (b). At each
deformation the coupling lies between the estimates from
$R_1$ and $R_2$ on that ring.


\begin{thebibliography}{99}
\bibitem{kramerswannier1941}
H. A. Kramers and G. H. Wannier,
Statistics of the two-dimensional ferromagnet. Part I,
\href{https://doi.org/10.1103/PhysRev.60.252}{Phys. Rev. \textbf{60}, 252 (1941)}.

\bibitem{seibergseifnashrishao}
N. Seiberg, S. Seifnashri, and S.-H. Shao,
Non-invertible symmetries and LSM-type constraints on a tensor product
Hilbert space,
\href{https://doi.org/10.21468/SciPostPhys.16.6.154}{SciPost Phys. \textbf{16}, 154 (2024)}.

\bibitem{fradkinsusskind1978}
E. Fradkin and L. Susskind,
Order and disorder in gauge systems and magnets,
\href{https://doi.org/10.1103/PhysRevD.17.2637}{Phys. Rev. D \textbf{17}, 2637 (1978)}.

\bibitem{aasen2016}
D. Aasen, R. S. K. Mong, and P. Fendley,
Topological defects on the lattice: I. The Ising model,
\href{https://doi.org/10.1088/1751-8113/49/35/354001}{J. Phys. A \textbf{49}, 354001 (2016)}.

\bibitem{seibergshao}
N. Seiberg and S.-H. Shao,
Majorana chain and Ising model---(non-invertible) translations, anomalies,
and emanant symmetries,
\href{https://doi.org/10.21468/SciPostPhys.16.3.064}{SciPost Phys. \textbf{16}, 064 (2024)}.

\bibitem{kadanoffceva1971}
L. P. Kadanoff and H. Ceva,
Determination of an operator algebra for the two-dimensional Ising model,
\href{https://doi.org/10.1103/PhysRevB.3.3918}{Phys. Rev. B \textbf{3}, 3918 (1971)}.

\bibitem{frohlich2004}
J. Fr\"ohlich, J. Fuchs, I. Runkel, and C. Schweigert,
Kramers--Wannier duality from conformal defects,
\href{https://doi.org/10.1103/PhysRevLett.93.070601}{Phys. Rev. Lett. \textbf{93}, 070601 (2004)}.

\bibitem{frohlich2007}
J. Fr\"ohlich, J. Fuchs, I. Runkel, and C. Schweigert,
Duality and defects in rational conformal field theory,
\href{https://doi.org/10.1016/j.nuclphysb.2006.11.017}{Nucl. Phys. B \textbf{763}, 354 (2007)}.

\bibitem{obrienfendley}
E. O'Brien and P. Fendley,
Lattice supersymmetry and order-disorder coexistence in the tricritical
Ising model,
\href{https://doi.org/10.1103/PhysRevLett.120.206403}{Phys. Rev. Lett. \textbf{120}, 206403 (2018)}.

\bibitem{kopp2005}
A. Kopp and S. Chakravarty,
Criticality in correlated quantum matter,
\href{https://doi.org/10.1038/nphys105}{Nat. Phys. \textbf{1}, 53 (2005)}.

\bibitem{verresen}
R. Verresen, N. G. Jones, and F. Pollmann,
Topology and edge modes in quantum critical chains,
\href{https://doi.org/10.1103/PhysRevLett.120.057001}{Phys. Rev. Lett. \textbf{120}, 057001 (2018)}.

\bibitem{yuli2024}
X.-J. Yu and W.-L. Li,
Fidelity susceptibility at the Lifshitz transition between the noninteracting
topologically distinct quantum critical points,
\href{https://doi.org/10.1103/PhysRevB.110.045119}{Phys. Rev. B \textbf{110}, 045119 (2024)}.

\bibitem{zhu}
R.-D. Zhu,
Systematic construction of Kramers--Wannier-like dualities in quantum
lattice models from integrability,
\href{https://arxiv.org/abs/2509.01853}{arXiv:2509.01853}.

\bibitem{seifnashrishao2026}
S. Seifnashri and S.-H. Shao,
Non-invertible quantum cellular automata I: Microscopic definition of
non-invertible symmetries,
\href{https://arxiv.org/abs/2611.22928}{arXiv:2611.22928}.

\bibitem{jordanwigner1928}
P. Jordan and E. Wigner,
\"Uber das Paulische \"Aquivalenzverbot,
\href{https://doi.org/10.1007/BF01331938}{Z. Phys. \textbf{47}, 631 (1928)}.

\bibitem{pfeuty1970}
P. Pfeuty,
The one-dimensional Ising model with a transverse field,
\href{https://doi.org/10.1016/0003-4916(70)90270-8}{Ann. Phys. (N.Y.) \textbf{57}, 79 (1970)}.

\bibitem{divakaran2007}
U. Divakaran and A. Dutta,
The effect of the three-spin interaction and the next nearest neighbor
interaction on the quenching dynamics of a transverse Ising model,
\href{https://doi.org/10.1088/1742-5468/2007/11/P11001}{J. Stat. Mech. (2007) P11001}.

\bibitem{niu2012}
Y. Niu, S. B. Chung, C.-H. Hsu, I. Mandal, S. Raghu, and S. Chakravarty,
Majorana zero modes in a quantum Ising chain with longer-ranged interactions,
\href{https://doi.org/10.1103/PhysRevB.85.035110}{Phys. Rev. B \textbf{85}, 035110 (2012)}.

\bibitem{rahmani2015}
A. Rahmani, X. Zhu, M. Franz, and I. Affleck,
Emergent supersymmetry from strongly interacting Majorana zero modes,
\href{https://doi.org/10.1103/PhysRevLett.115.166401}{Phys. Rev. Lett. \textbf{115}, 166401 (2015)};
\href{https://doi.org/10.1103/PhysRevLett.116.109901}{\textbf{116}, 109901(E) (2016)}.

\bibitem{rahmani2015phase}
A. Rahmani, X. Zhu, M. Franz, and I. Affleck,
Phase diagram of the interacting Majorana chain model,
\href{https://doi.org/10.1103/PhysRevB.92.235123}{Phys. Rev. B \textbf{92}, 235123 (2015)};
\href{https://doi.org/10.1103/PhysRevB.93.119901}{\textbf{93}, 119901(E) (2016)}.

\bibitem{fagotti2017}
M. Fagotti,
Charges and currents in quantum spin chains: Late-time dynamics and
spontaneous currents,
\href{https://doi.org/10.1088/1751-8121/50/3/034005}{J. Phys. A \textbf{50}, 034005 (2017)}.

\bibitem{gross2012index}
D. Gross, V. Nesme, H. Vogts, and R. F. Werner,
Index theory of one dimensional quantum walks and cellular automata,
\href{https://doi.org/10.1007/s00220-012-1423-1}{Commun. Math. Phys. \textbf{310}, 419 (2012)}.

\bibitem{titchmarsh1926}
E. C. Titchmarsh,
Reciprocal formulae involving series and integrals,
\href{https://doi.org/10.1007/BF01283842}{Math. Z. \textbf{25}, 321 (1926)}.

\bibitem{banueloskwasnicki2024}
R. Ba\~nuelos and M. Kwa\'snicki,
The $\ell^p$ norm of the Riesz--Titchmarsh transform for even integer $p$,
\href{https://doi.org/10.1112/jlms.12888}{J. Lond. Math. Soc. \textbf{109}, e12888 (2024)}.

\bibitem{dritschelrovnyak}
M. A. Dritschel and J. Rovnyak,
The operator Fej\'er--Riesz theorem,
\href{https://arxiv.org/abs/0903.3639}{arXiv:0903.3639},
Theorem~2.1 and the uniqueness statement in Sec.~2.

\bibitem{vaidyanathan1993}
P. P. Vaidyanathan,
\textit{Multirate Systems and Filter Banks}
(Prentice Hall, Englewood Cliffs, NJ, 1993).

\bibitem{su2022}
J. Su, W. Byeon, and F. Huang,
Scaling-up diverse orthogonal convolutional networks by a paraunitary framework,
\href{https://proceedings.mlr.press/v162/su22a.html}{Proc. Mach. Learn. Res. \textbf{162}, 20546 (2022)},
Theorem~C.7.

\bibitem{ranard2022converse}
D. Ranard, M. Walter, and F. Witteveen,
A converse to Lieb--Robinson bounds in one dimension using index theory,
\href{https://doi.org/10.1007/s00023-022-01193-x}{Ann. Henri Poincar\'e \textbf{23}, 3905 (2022)}.

\bibitem{cirac2021}
J. I. Cirac, D. P\'erez-Garc\'ia, N. Schuch, and F. Verstraete,
Matrix product states and projected entangled pair states: Concepts, symmetries, and theorems,
\href{https://doi.org/10.1103/RevModPhys.93.045003}{Rev. Mod. Phys. \textbf{93}, 045003 (2021)}.

\bibitem{noteoddlength}
Footnote~40 of the \href{https://arxiv.org/pdf/2401.12281\#page=51}{arXiv version}
of Ref.~\cite{seibergseifnashrishao} states that the number of nearly
degenerate ground states remains a multiple of three even when
translation symmetry is spontaneously broken. The Hamiltonian in
Eq.~\eqref{eq:afparent}
provides a counterexample on odd rings.

\bibitem{cardy1986}
J. L. Cardy,
Operator content of two-dimensional conformally invariant theories,
\href{https://doi.org/10.1016/0550-3213(86)90552-3}{Nucl. Phys. B \textbf{270}, 186 (1986)}.

\bibitem{calabresecardy2004}
P. Calabrese and J. Cardy,
Entanglement entropy and quantum field theory,
\href{https://doi.org/10.1088/1742-5468/2004/06/P06002}{J. Stat. Mech. (2004) P06002}.
\end{thebibliography}
\end{document}